\documentclass[a4paper,fleqn]{cas-sc}

\usepackage[numbers,sort&compress]{natbib}
\usepackage{subcaption}
\usepackage{float}
\usepackage{booktabs}
\usepackage{graphicx}
\usepackage[most]{tcolorbox}
\usepackage{booktabs,multirow,threeparttable,caption}
\usepackage{tabularx,listings}
\usepackage{tcolorbox}
\tcbuselibrary{skins,breakable}

\definecolor{RQTitle}{HTML}{1E4FB3}

\definecolor{RQBackground}{HTML}{EAF3FF}

\definecolor{RQBorder}{HTML}{7AA7E0}

\newtcolorbox{rqanswer}[1]{
    enhanced,
    breakable,
    title={Answer to #1.},
    fonttitle=\bfseries,
    coltitle=white,
    colbacktitle=RQTitle,
    colback=RQBackground,
    colframe=RQBorder,
    coltext=black,
    boxrule=0.5pt,
    titlerule=0pt,
    arc=1.2mm,
    boxsep=0pt,
    left=9pt,
    right=9pt,
    top=8pt,
    bottom=8pt,
    lefttitle=9pt,
    righttitle=9pt,
    toptitle=5pt,
    bottomtitle=5pt,
    before skip=10pt,
    after skip=10pt
}

\def\tsc#1{\csdef{#1}{\textsc{\lowercase{#1}}\xspace}}
\tsc{WGM}
\tsc{QE}
\begin{document}
\let\WriteBookmarks\relax
\def\floatpagepagefraction{1}
\def\textpagefraction{.001}

\shorttitle{CAGE: Fine-Grained Code Clone Detection}    

\shortauthors{M. Li et~al.}

\title [mode = title]{CAGE: Fine-Grained Code Clone Detection via Class-Aware Guided Evidence Fusion}


% % Title footnote 1.
% % eg: \tnotetext[1]{Title footnote text}


\author[1]{Mengdi Li}[orcid=0009-0005-4563-4837]
\ead{limengdi24@mails.ucas.ac.cn}

\author[2]{Yuming Liu}
\ead{24009290010@stu.xidian.edu.cn}

\author[2]{He Wang}
\ead{hewang@xidian.edu.cn}

\author[3]{Zifeng Xu}
\ead{zfxu@hainanu.edu.cn}

\author[1]{Yuqing Zhang}
\cormark[1]
\ead{zhangyq@nipc.org.cn}

% Affiliations
\affiliation[1]{
    organization={School of Computer Science and Technology,
                  University of Chinese Academy of Sciences},
    city={Beijing},
    country={China}
}

\affiliation[2]{
    organization={School of Cyber Engineering,
                  Xidian University},
    city={Xi'an},
    country={China}
}

\affiliation[3]{
    organization={Hainan University},
    country={China}
}

% Corresponding author
\cortext[1]{Corresponding author.}




\begin{abstract}
Code clone detection supports software maintenance by identifying
duplicated or similar code, but binary detection does not report
clone types, limiting the information available for maintenance
decisions. Fine-grained code clone detection extends this task
to clone-type prediction, requiring reliable type annotations
and representations that distinguish among clone categories.
Because the Weakly Type-3/Type-4 region in BigCloneBench does
not provide verified Type-4 labels, we construct a manually
validated Type-4 subset and establish partitions that control
code identity overlap. To learn discriminative code
representations, we propose CAGE (Class-Aware Guided Evidence
Fusion), which first fuses class support derived from explicit
pairwise code features with CodeBERT representations and then
incorporates abstract syntax tree (AST)-derived structural
evidence through cross-attention. Across ten runs under this
protocol, CAGE achieves a mean Macro-F1 of 88.64\%, exceeding
the strongest evaluated baseline by 5.27 percentage points.
Its largest class-wise advantage is on Type-4, where F1 exceeds
the strongest baseline for this category by 12.59 percentage
points. Ablation results indicate that class support yields a larger Macro-F1 gain than AST-derived structural evidence, while the latter primarily improves Type-4 classification performance. Comparisons among the tested fusion configurations favor integrating class support before structural refinement. Beyond fine-grained classification,
CAGE models trained independently on each binary dataset achieve
Macro-F1 scores of 94.06\% on OJClone and 80.90\% on Google
Code Jam, ranking second and first, respectively, among the
reported models. This work contributes a fine-grained evaluation
protocol, a fusion architecture, and empirical findings on
complementarity across clone types and the role of fusion order.
\end{abstract}


\begin{highlights}
\item CAGE fuses complementary evidence to detect clones and distinguish clone types.
\item Manually validated Type-4 pairs and identity-aware partitions control code overlap.
\item CAGE leads in mean Macro-F1 and mean F1 for all clone types on BigCloneBench.
\item Evidence contributions vary by clone type, and fusion order affects performance.
\item CAGE also achieves competitive binary detection on OJClone and Google Code Jam.
\end{highlights}

% Keywords

\maketitle

\section{Introduction}
\label{sec:introduction}

Code clones are fragments of source code that are identical or similar
in text, syntax, or functionality \cite{ROY2009470}. Their detection
supports software maintenance and evolution \cite{6747168}.

The conventional clone taxonomy distinguishes Type-1 through Type-4
clones. Type-1 clones are identical except for differences in whitespace,
layout, and comments. Type-2 clones preserve the same syntactic structure
while allowing changes in identifiers, literals, or types. Type-3 clones
retain syntactic similarity despite statement-level additions,
modifications, or deletions, whereas Type-4 clones implement equivalent
functionality through substantially different syntactic structures.

These distinctions can inform maintenance decisions: near-identical
clones may be suitable for coordinated updates or refactoring, whereas
substantially modified or functionally related clones may require
separate assessments of change impact and functional correspondence.
Prior work also reports differences in defect-related risk across clone
types \cite{mondal2018bug}. Although binary detectors such as DeepSim
\cite{zhao2018deepsim} identify clone relationships, their outputs do not
convey the type information relevant to these maintenance scenarios.
Moving from binary detection to fine-grained code clone detection also
requires reference annotations that reliably distinguish the target
types.

BigCloneBench (BCB) \cite{Svajlenko2014BCB} is a widely used Java benchmark
that groups clone pairs into syntactic-similarity regions after
normalization \cite{7332459,7816515}. For fine-grained evaluation, its
Weakly Type-3/Type-4 candidates require further validation before being used as Type-4
examples, because prior investigations have questioned the suitability
of this region as ground truth for semantic clone detection
\cite{Krinke2022BCBHarmful,Krinke2025Misuse}.

Type annotations provide a reference for evaluation, while code
representations supply the evidence used by models to distinguish clone
types. Token-based methods such as SourcererCC
\cite{Sajnani2016SourcererCC} provide explicit lexical similarity signals,
while CodeBERT \cite{Feng2020CodeBERT}, GraphCodeBERT
\cite{Guo2021GraphCodeBERT}, and UniXcoder \cite{Guo2022UniXcoder} provide
pretrained representations with different modeling biases; these
approaches offer distinct sources of code evidence for clone-type
discrimination. This raises two empirical questions: whether these
sources provide complementary information for different clone types,
and whether their fusion strategy and integration order affect clone-type classification.

To address these evaluation and modeling questions, we establish a
fine-grained BCB evaluation protocol and propose CAGE (Class-Aware Guided
Evidence Fusion). The protocol combines a manually validated Type-4
subset drawn from Weakly Type-3/Type-4 (WT3/T4) candidates with Non-clone and Type-1--Type-3
pairs, using partitions that control code identity overlap. CAGE derives
a class-support vector from explicit pairwise code features and fuses
it with the representation produced by CodeBERT. The fused
representation then queries abstract syntax tree (AST)-derived
structural tokens through cross-attention, incorporating structural
evidence before the final prediction.

We evaluate CAGE on BCB through comparisons with representative
baselines, component and fusion ablations, and class-wise prediction
analyses. Across ten runs, CAGE achieves a mean Macro-F1 of 88.64\%,
which is 5.27 percentage points higher than that of UniXcoder, the
strongest baseline on this metric. Its mean Type-4 F1 reaches 76.64\%,
which is 12.59 percentage points higher than that of UniXcoder. We
conduct additional binary evaluations on OJClone
\cite{mou2016convolutional} and Google Code Jam (GCJ)
\cite{zhao2018deepsim}, training CAGE independently on each dataset
under its respective partitioning protocol.

Our contributions are as follows:
\begin{itemize}
    \item We construct a manually validated Type-4 subset from BCB's
    WT3/T4 candidates and establish a fine-grained evaluation protocol
    that controls code identity overlap across partitions.

    \item We propose CAGE, a multi-view architecture that first fuses
    explicit class support with CodeBERT representations and then
    incorporates AST-derived structural evidence through
    cross-attention.

    \item We characterize overall and class-wise performance and use
    matched ablations to quantify the contributions of the evidence
    views and the effects of fusion order. Additional binary
    evaluations on OJClone and GCJ assess the architecture under
    different programming languages and partitioning protocols.
\end{itemize}

The source code of CAGE is publicly available at
\url{https://github.com/LMD4790/CAGE}. The remainder of this paper is organized as follows.
Section~\ref{sec:related-work} reviews related work, and
Section~\ref{sec:empirical-motivation} presents the empirical motivation.
Sections~\ref{sec:dataset-construction} and~\ref{sec:methodology}
describe the dataset construction and CAGE methodology, respectively.
Section~\ref{sec:experiments} reports the experimental settings
and results.
Section~\ref{sec:discussion} discusses the implications, limitations,
and future directions, and Section~\ref{sec:conclusion} concludes
the paper.
\section{Related Work}
\label{sec:related-work}

Zakeri-Nasrabadi et al. \cite{zakeri2023slr} surveyed code clone detection methods, tools, datasets, and challenges, covering lexical, structural, semantic, and learning-based approaches. Building on this perspective, we organize prior work around clone evaluation, code representation, and heterogeneous evidence integration.

\subsection{Benchmarks and Evaluation}

The conventional clone taxonomy distinguishes Type-1--Type-4 clones according to textual, syntactic, and functional similarity \cite{ROY2009470}. At the benchmark level, BCB operationalizes this taxonomy by identifying Type-1 and Type-2 pairs using type-specific normalization rules and grouping the remaining annotated clone pairs into Very-Strongly Type-3 (VST3), Strongly Type-3 (ST3), Moderately Type-3 (MT3), and Weakly Type-3/Type-4 (WT3/T4) regions according to the lower of their normalized line-level and token-level similarity \cite{7332459,7816515}. However, these regions do not by themselves establish reliable semantic labels. Krinke and Ragkhitwetsagul \cite{Krinke2022BCBHarmful} found that 86\% of 100 manually examined WT3/T4 pairs associated with the ``Copy File'' functionality were false positives. In a subsequent study, Krinke and Ragkhitwetsagul \cite{Krinke2025Misuse} reported that 379 of 406 sampled WT3/T4 pairs (93.3\%) were classified as false positives through human consensus, under an operational definition requiring the shared task to constitute the main overall purpose of both methods. These findings indicate that WT3/T4 pairs require semantic validation before being treated as Type-4 examples.

Because tool-level evaluation relies on these labels, their reliability also affects the interpretation of detector performance. Svajlenko and Roy \cite{7816515} introduced BigCloneEval, which leverages BCB's reference annotations to report recall by clone category and syntactic-similarity region. By contrast, Lu et al. \cite{lu2021codexglue} cast the BigCloneBench clone-detection task in CodeXGLUE as binary classification over filtered BCB data. This task determines whether a code pair is clone-related but does not assign a clone-type label. The limitation is relevant to software maintenance because bug-proneness and maintenance priority may differ across clone types; for example, Mondal et al. \cite{mondal2018bug} found that Type-3 clones were more bug-prone than Type-1 and Type-2 clones in nine studied systems. These observations motivate type-aware clone analysis, which supplements clone detection with information about the predicted type of each pair.

Beyond binary clone-versus-non-clone detection, recent learning-based studies also use heterogeneous clone-label schemes. Ismail et al. \cite{ismail2026semantic} combined the Baf and Jimple intermediate representations in a model based on a bidirectional long short-term memory (BiLSTM) network. In their BCB evaluation, Type-1 and Type-2 clones formed a single class, whereas VST3, ST3, MT3, and WT3/T4 were retained as separate classes. More broadly, evaluation settings vary between binary clone-versus-non-clone labels and multiclass clone-type labels. The exact class set matters because BCB treats WT3/T4 as one combined category rather than separating WT3 and Type-4.

Functional similarity is likewise operationalized differently across datasets. Wei and Li \cite{wei2017supervised} evaluated CDLH (Clone Detection with Learning to Hash) on OJClone, a dataset derived from the online-judge program collection introduced by Mou et al. \cite{mou2016convolutional}. They regarded submissions to the same problem as clone pairs and submissions to different problems as non-clone pairs, thereby using problem identity as a proxy for functional similarity. For GCJ, Zhao and Huang \cite{zhao2018deepsim} labeled solutions to the same competition problem as functionally similar and solutions to different problems as dissimilar.

These differences also affect data partitioning and generalization. When a dataset contains multiple implementations of the same problem or functionality, separating code pairs across partitions does not necessarily separate the underlying code fragments or functionality identities. Liu et al. \cite{liu2021unseen} investigated generalization to unseen functionalities, whereas Sonnekalb et al. \cite{sonnekalb2022generalizability} observed a substantial decline in CodeBERT's F1 score when code snippets and functionality IDs differed from those used for model building. Clone-detection evaluations should therefore specify whether the test data contain unseen code snippets, unseen functionality IDs, or both. For type-aware clone analysis, class-wise results should likewise be interpreted together with explicit label definitions and a clear account of whether code fragments and functionality IDs overlap across the training and test partitions.

\subsection{Code Representations}

The evaluation requirements discussed above inform the choice of code representations for distinguishing clone types. In their systematic review, Zakeri-Nasrabadi et al. \cite{zakeri2023slr} describe lexical approaches as comparing code fragments through tokens and token-derived features. Sajnani et al. \cite{Sajnani2016SourcererCC} developed SourcererCC, which uses token-based indexing to support scalable detection of exact and near-miss clones. Wang et al. \cite{WANG2023111618} proposed CCStokener, which enriches token representations with AST paths and token-relation information. Feng et al. \cite{Toma-main} introduced Toma, which uses token-type sequences and multiple similarity measures to construct features for a machine-learning classifier. Glani et al. \cite{glani2025ccdive} proposed CCDive, which uses progressive abstraction and local sequence alignment to detect transformations in large-gap Type-3 clones. These methods render lexical correspondence explicit; however, such correspondence may provide limited discriminative information for distinguishing clones when implementations differ substantially in their token sequences.

Structural representations capture code through its syntactic organization and broader program structure. Jiang et al. \cite{jiang2007deckard} introduced DECKARD, which represents AST subtrees with numerical vectors derived from syntax-tree node counts. Zhang et al. \cite{zhang2019novel} proposed an AST-based neural network (ASTNN), which splits each AST into a sequence of statement trees, encodes each tree, and aggregates their representations with a bidirectional recurrent network; they evaluated this representation for code clone detection. Xu et al. \cite{Xu2024DSFM} developed DSFM for functional clone detection by modeling deep interactions between subtrees from two code snippets. Hu et al. \cite{Hu2023FineGrainedCC} proposed Tamer, which uses block-based AST splitting to detect and localize syntactic clones. Sch{\"a}fer et al. \cite{10473623} introduced StoneDetector, which uses dominator trees to model program organization and detect structural clones and subclones. Together, these methods capture structural information at different granularities, from subtree summaries and learned neural representations to code blocks and broader program organization.

Pretrained code models provide contextual representations that can be combined with explicit lexical and structural features. Feng et al. \cite{Feng2020CodeBERT} introduced CodeBERT to learn contextual representations of code and natural language. Ahmad et al. \cite{ahmad2021plbart} proposed PLBART, a sequence-to-sequence model pretrained on Java and Python functions and natural-language text collected from GitHub and Stack Overflow, respectively; they also evaluated it on code clone detection. Guo et al. \cite{Guo2021GraphCodeBERT} incorporated data-flow information into GraphCodeBERT's pretraining. In a subsequent study, Guo et al. \cite{Guo2022UniXcoder} introduced UniXcoder, which uses cross-modal pretraining to learn code representations. Wang et al. \cite{wang2021codet5} proposed CodeT5 with identifier-aware pretraining objectives. Gong et al. \cite{gong2024astt5} introduced AST-T5, which incorporates syntactic structure through AST-aware segmentation and AST-aware span corruption. Arshad et al. \cite{arshad2022codebert} conducted a replication study of CodeBERT for code clone detection. These studies motivate examining whether explicit lexical and structural features provide complementary information to contextual representations for distinguishing clone types.

\subsection{Multi-View Fusion}

The complementary nature of lexical, structural, and contextual
representations motivates the integration of heterogeneous code
information. Hua et al. \cite{Hua2021FCCA} proposed a functional code clone detector using attention (FCCA), which combines token sequences, ASTs, and control-flow graphs. Its classifier assigns code pairs to five classes: Non-clone and Type-1--Type-4. Its category-wise results include BCB's combined WT3/T4 region, which contains pairs with low syntactic similarity. The paper describes random data splitting but does not explicitly establish code-fragment-disjoint or functionality-disjoint evaluation.
Wang et al. \cite{9054857} proposed the flow-augmented abstract syntax tree (FA-AST) representation, which augments ASTs with explicit control-flow and data-flow edges. Whereas FCCA combines distinct
representation views, FA-AST integrates syntax and flow relations
within an augmented graph. These approaches illustrate different
ways of coordinating heterogeneous information for code clone
detection.

Panchal et al. \cite{panchal2026metrics} provide a complementary evaluation perspective by assessing lexical, structural, semantic, and behavioral metrics in a three-class setting comprising Type-1/Type-2, Type-3, and Type-4. Their evaluation distinguishes clone types among known clone pairs rather than jointly performing clone-versus-non-clone detection and clone-type classification.

Taken together, these studies point to three issues in evaluating type-aware clone analysis. First, differences in label composition complicate comparisons across evaluations, particularly when WT3/T4 labels are treated as Type-4 ground truth without additional semantic validation, as cautioned by Krinke and Ragkhitwetsagul \cite{Krinke2025Misuse}. Second, it remains important to determine how lexical, structural, and contextual representations contribute to distinctions among clone types. Third, the benefits of coordinating these representations should be assessed in a setting that jointly distinguishes non-clone pairs and Type-1--Type-4 clones, with explicit controls on code overlap across partitions. These issues motivate the empirical investigation in Section~\ref{sec:empirical-motivation}.

\section{Empirical Motivation}
\label{sec:empirical-motivation}

Motivated by the evaluation, representation, and fusion gaps identified in the related work, we cast the BCB task as a five-class fine-grained clone-type classification problem that jointly predicts Non-clone and Type-1--Type-4 pairs. Within this context, we examine whether explicit-feature, CodeBERT semantic, and AST-derived structural evidence provide similar predictive information across clone categories or instead play different roles.

\subsection{Design Requirements}

To make this question empirically testable, we define four design requirements. First, the evaluation should use manually validated Type-4 labels rather than treating the original WT3/T4 region as reliable semantic ground truth \cite{Krinke2025Misuse}. Second, to control code overlap across partitions, data partitioning should enforce separation by function IDs, normalized-code fingerprints, and unordered code-pair identifiers, as specified in Section~\ref{sec:dataset-construction}. Third, the model should preserve the distinctions among non-clone pairs and the conventional clone types instead of collapsing related categories. Fourth, the evaluation should determine whether different evidence sources provide complementary information for individual categories rather than assuming that all views have the same predictive role. The first three requirements define the evaluation basis, whereas the fourth motivates the analysis of category-dependent evidence. We therefore analyze the three evidence views on the validation split.

\subsection{Category-Dependent Evidence Patterns}

We begin by comparing category-level discrimination across the explicit-feature, CodeBERT semantic, and AST-derived structural views, using signed one-versus-rest scores computed for selected explicit features, CodeBERT class-posterior dimensions, and AST-derived relations, respectively. The explicit-feature view characterizes each code pair by 20 features that span lexical similarity, token and size relations, similarity summary statistics, and cross-metric interactions. The AST-derived structural view condenses each code fragment into 18 statistics spanning global structure, node composition, control-flow and exception-handling constructs, and program-element composition, whereas the CodeBERT semantic view draws on class-posterior dimensions. The explicit features and AST statistics are described in Section~\ref{sec:multi-view-extraction}, with implementation details provided in Appendix~\ref{app:implementation-details}.

\begin{figure}[pos=H]
    \centering
    \includegraphics[width=0.96\linewidth]{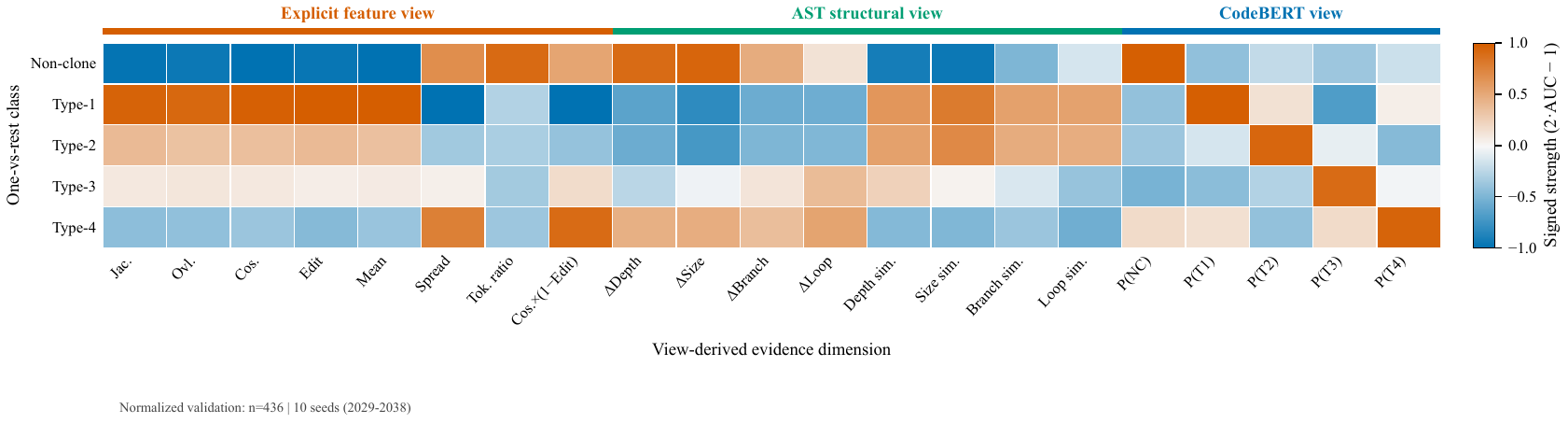}
    \caption{Evidence patterns across explicit features, AST structural relations,
and CodeBERT class posteriors. Each cell shows the signed one-versus-rest score
\(2\mathrm{AUC}-1\), with magnitude indicating ranking separation and sign
indicating association direction.}
    \label{fig:motivation-evidence-landscape}
\end{figure}

For each selected dimension, we compute a signed one-versus-rest score as \(2\mathrm{AUC}-1\), where AUC denotes the area under the receiver operating characteristic (ROC) curve. The magnitude of the score measures ranking separation between the target category and the remaining categories, while its sign indicates the direction of association with the target category \cite{fawcett2006roc}. Figure~\ref{fig:motivation-evidence-landscape} presents the resulting evidence patterns. For readability, the figure displays eight representative dimensions from the explicit-feature view and the AST-derived structural view, together with all class-posterior dimensions from CodeBERT. These displayed dimensions summarize the main evidence families, while the model retains the complete explicit and structural representations.

The selected explicit similarity features yield strong evidence for the classification of Type-1, Non-clone, and Type-4 pairs. Edit similarity reaches a signed one-versus-rest score of \(1.000\) for Type-1, mean similarity is strongly negatively associated with non-clones at \(-0.997\), and the cosine--edit interaction is the strongest displayed explicit dimension for Type-4 at \(0.908\).

Among the displayed dimensions, CodeBERT class-posterior dimensions provide the strongest class-level evidence for Type-2 and Type-3, with signed scores of \(0.938\) and \(0.910\), respectively. AST-derived relations also exhibit category-dependent association patterns. These results motivate a model-level analysis that examines AST-derived structural statistics jointly with explicit features and the CodeBERT semantic representation.

Overall, the displayed evidence dimensions exhibit category-dependent predictive relevance. A dimension that is highly informative for one category may provide limited information for another. These scores characterize one-versus-rest ranking separation for individual dimensions and should not be interpreted as the class-wise recall of the corresponding multiclass models.

\subsection{View-Specific Predictive Roles}

\begin{figure}[pos=H]
    \centering

    \begin{subfigure}[t]{0.38\textwidth}
        \vspace{0pt}
        \centering
        \includegraphics[height=4.1cm]{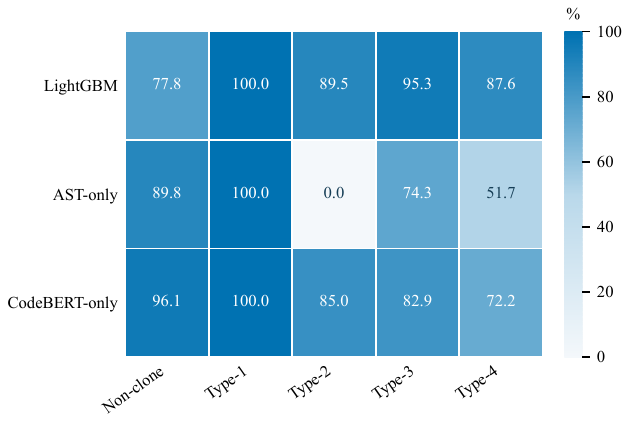}
        \caption{Per-class recall of the individual views.}
        \label{fig:motivation-view-recall}
    \end{subfigure}
    \hfill
    \begin{subfigure}[t]{0.60\textwidth}
        \vspace{0pt}
        \centering
        \includegraphics[height=4.1cm]{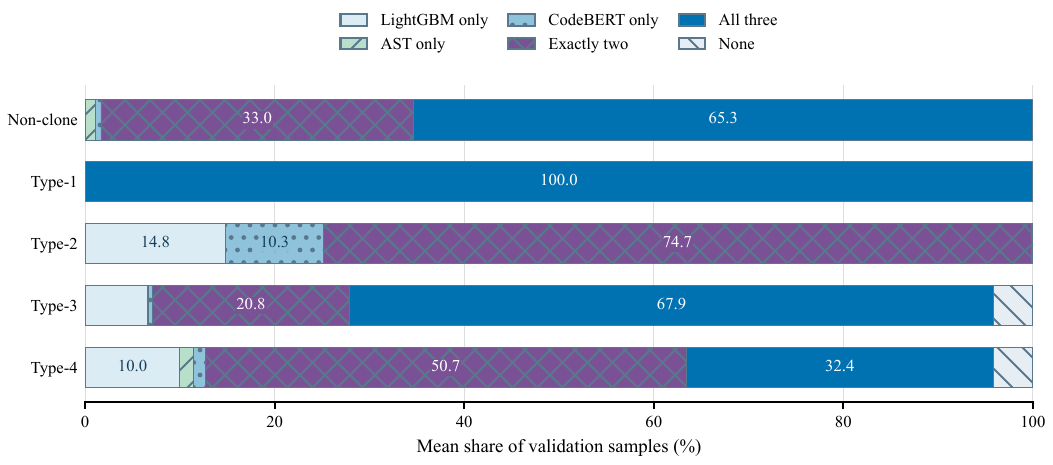}
        \caption{Within-class overlap of correct predictions.}
        \label{fig:motivation-correctness-overlap}
    \end{subfigure}

    \caption{View-specific predictive roles of independently trained Light Gradient Boosting Machine (LightGBM), AST-only, and CodeBERT models on the validation split.}
    \label{fig:motivation-view-complementarity}
\end{figure}

The evidence patterns above concern individual dimensions. We next examine whether these differences are reflected in independently trained single-view models. Figure~\ref{fig:motivation-view-complementarity} presents per-class recall in panel~\subref{fig:motivation-view-recall} and within-class overlap of correct predictions in panel~\subref{fig:motivation-correctness-overlap}.

The LightGBM model trained on the explicit feature view \cite{ke2017lightgbm} performs better than the CodeBERT model on Type-2, Type-3, and Type-4, with recall values of \(89.5\%\), \(95.3\%\), and \(87.6\%\), respectively, compared with \(85.0\%\), \(82.9\%\), and \(72.2\%\). In contrast, CodeBERT performs better on non-clones, achieving \(96.1\%\) recall compared with \(77.8\%\) for LightGBM. Both models reach \(100.0\%\) recall on Type-1, indicating that near-identical pairs can be reliably identified from either view.

The AST-only model also achieves \(100.0\%\) recall on Type-1, but its recall drops to \(0.0\%\) on Type-2 and to \(74.3\%\) and \(51.7\%\) on Type-3 and Type-4, respectively. In particular, the Type-2 validation examples are classified as Type-1. The selected statistics capture structural properties such as code scale, node composition, and control-flow density, but do not encode identifier or literal changes. This result highlights the limited discriminative capacity of the selected AST statistics for Type-1 versus Type-2 and motivates integrating AST-derived structural evidence with explicit lexical features and the CodeBERT semantic representation.

Correct-prediction coverage further reveals the complementarity among the three views. LightGBM provides exclusive correct coverage for \(14.8\%\), \(6.6\%\), and \(10.0\%\) of Type-2, Type-3, and Type-4 validation examples, respectively, while CodeBERT provides exclusive coverage for \(0.6\%\) of non-clones and \(10.3\%\) of Type-2 examples. AST-only contributes limited but nonzero exclusive coverage, including \(1.1\%\) of non-clones, \(0.1\%\) of Type-3, and \(1.5\%\) of Type-4 examples. Most Type-2 examples are correctly handled by exactly two views, whereas non-clone and Type-3 examples are more often correctly classified by all three views. Type-4 exhibits a more mixed pattern, with substantial proportions correctly classified by either two or all three views. Overall, these results show that the three views cover different subsets of correctly classified examples, providing empirical motivation for integrating their evidence.

\subsection{Evidence Integration Implications}

These findings motivate a role-aware evidence integration strategy. Explicit features provide pair-specific class-support information and are integrated with the pretrained CodeBERT representation, while AST statistics contribute complementary structural evidence through input-dependent integration. This design allows the structural contribution to adapt to each code pair rather than being fixed globally.

The resulting design assigns complementary roles to the three evidence views: the explicit-feature view provides the class-support vector, the CodeBERT semantic view provides the semantic representation, and the AST-derived structural view provides structural tokens. The benefits of these role assignments and integration mechanisms are examined in the following sections through baseline comparisons, controlled ablations, and cross-task experiments.
\section{Fine-Grained Clone Dataset Construction}
\label{sec:dataset-construction}

\begin{figure}[pos=H]
    \centering
    \includegraphics[width=\linewidth]{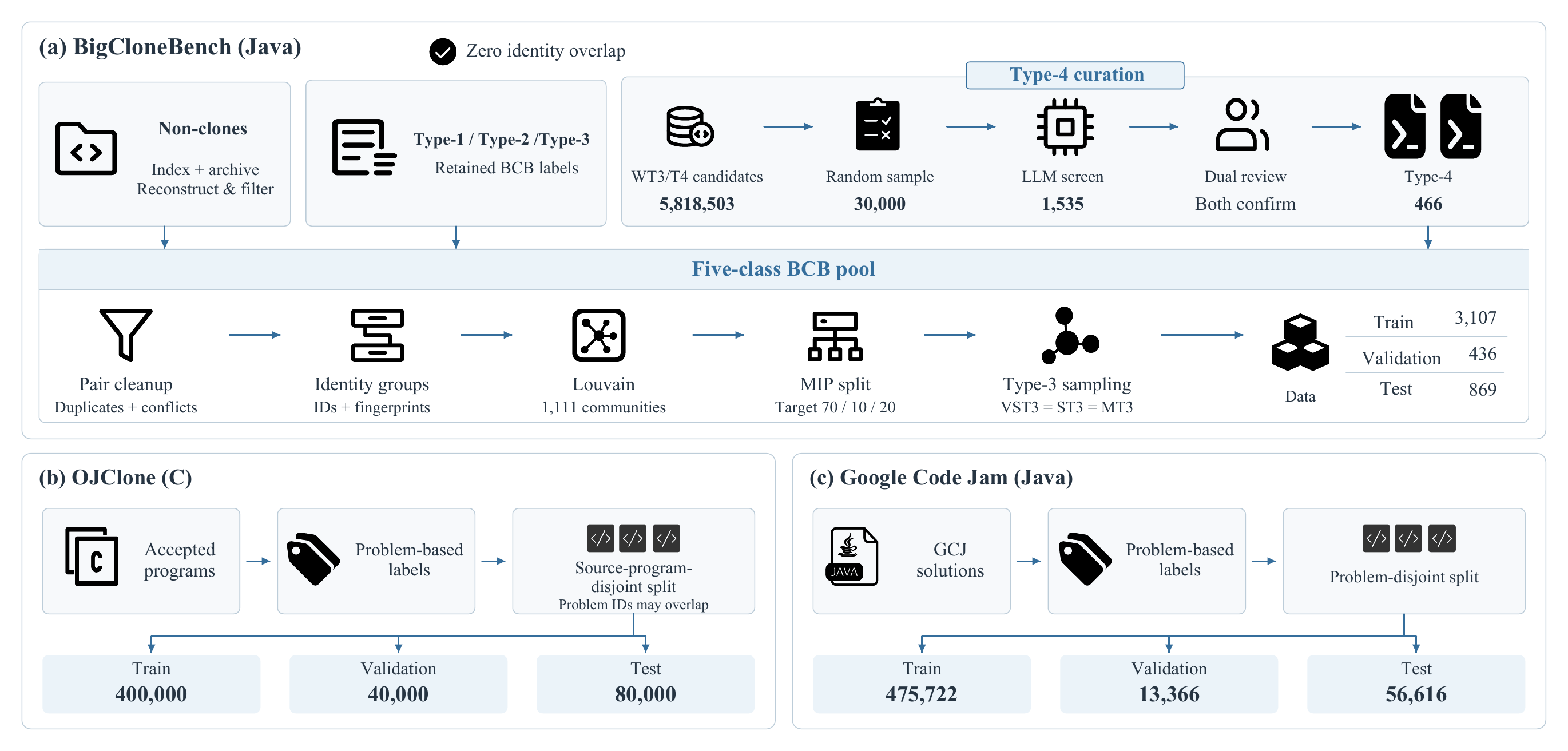}
    \caption{Manually validated Type-4 subset and additional datasets used
    for cross-dataset evaluation. The figure presents two complementary
    processing streams. The BCB workflow combines reconstructed non-clone
    pairs, retained Type-1--Type-3 relations, and a separately curated
    Type-4 subset. Non-clone pairs are reconstructed from the public
    non-clone index and source-code archive associated with Feng et al.'s \cite{Toma-main}
    token-based clone-detection study. The remaining panels summarize the
    independent processing and disjoint partitioning protocols for
    OJClone and GCJ.}
    \label{fig:data-processing-flow}
\end{figure}

We construct an evaluation benchmark from BCB \cite{Svajlenko2014BCB,7332459} with a manually validated Type-4 subset and leakage-controlled partitioning. Figure~\ref{fig:data-processing-flow} summarizes the data-processing workflows used in our evaluation, including the construction and partitioning of BCB and the independent processing protocols for OJClone \cite{wei2017supervised,mou2016convolutional} and GCJ \cite{zhao2018deepsim}. This section describes the construction of the BCB pool, including Type-4 curation and identity-aware partitioning. The OJClone and GCJ datasets and their respective partitioning protocols are described in Section~\ref{sec:datasets-protocols}.

\subsection{BCB Pool Construction}
\label{sec:bcb-pool-construction}

The BCB pool is assembled from three sources. Non-clone pairs are
reconstructed from the public non-clone index and source-code archive
associated with Feng et al.'s token-based clone-detection study
\cite{Toma-main}. Type-1--Type-3 clone pairs are retained from the
original BCB release, whereas Type-4 pairs are obtained from a separately
curated subset. The reconstructed non-clone candidates are filtered using
function-ID resolvability, distinct code endpoints, minimum fragment
length, non-identical code fragments, unordered code-pair deduplication,
and the absence of hash overlap with the retained clone pairs.

Type-1 and Type-2 pairs are retained from the original BCB release,
whereas Type-3 pairs are drawn from the VST3, ST3, and MT3 regions. In
contrast, the original WT3/T4 labels are not directly adopted as Type-4
ground-truth labels because of their limited semantic reliability
\cite{Krinke2022BCBHarmful,Krinke2025Misuse}.

Specifically, from 5,818,503 original WT3/T4 candidate pairs, we randomly
sample 30,000 pairs, of which 1,535 are retained through large language
model (LLM)-assisted prescreening. This prescreening step reduces the
manual-review workload rather than determining the final labels. Its configuration and screening criteria are detailed in Appendix~\ref{app:type4-annotation}.

Following prescreening, two independent reviewers assess the 1,535
retained candidates for functional equivalence. Only pairs confirmed by
both reviewers are accepted as Type-4 clones. The reviewers achieve an
observed agreement of 88.08\% and a Cohen's $\kappa$ of 0.742
\cite{cohen1960coefficient}, with a 95\% confidence interval of
[0.71, 0.78]. This process yields 466 jointly confirmed pairs, which form
the final manually validated Type-4 subset.

To further assess the reliability of LLM-assisted prescreening, we
randomly sample 200 pairs from the 28,465 excluded candidate pairs and
apply the same dual-reviewer protocol. The audit identifies one
additional Type-4 pair. The observed positive rate among the audited
excluded candidates is therefore $1/200$, or 0.5\%. The corresponding
95\% Wilson confidence interval is 0.09\%--2.78\%
\cite{wilson1927probable}, providing a quantitative estimate of potential
omissions during prescreening. After this process, the reconstructed
non-clone pairs, retained Type-1--Type-3 relations, and manually validated
Type-4 subset form the combined BCB pool.

\subsection{Identity-Aware Partitioning}
\label{sec:identity-aware-partitioning}

Before assignment to the training, validation, or test partitions,
pair-level deduplication and label-conflict removal are applied to the
combined BCB pool. To reduce cross-partition leakage, we construct
identity groups using function IDs together with raw-code,
Type-1-normalized, and Type-2-normalized fingerprints. Fragments
connected through any of these identity relations are placed in the same
identity group, preventing equivalent or normalization-related code
instances from being separated across partitions.

Louvain community detection is then applied to the resulting identity
graph, producing 1,111 indivisible code communities
\cite{blondel2008fast}. A mixed-integer programming (MIP) procedure
assigns complete communities to the training, validation, and test
partitions while targeting an approximately 7:1:2 partition ratio.

Within each partition, VST3, ST3, and MT3 are sampled in equal numbers,
whereas Type-1, Type-2, and Type-4 pairs are retained in full. The
resulting BCB partitions contain 3,107 training pairs, 436 validation
pairs, and 869 test pairs.

Following pair-level deduplication and community-level assignment, the
partitions have zero cross-partition overlap in function IDs, raw-code
fingerprints, Type-1-normalized fingerprints, Type-2-normalized
fingerprints, and unordered code-pair identifiers. These constraints
provide a leakage-controlled basis for evaluating CAGE. Together, the
manually validated Type-4 subset and identity-aware partitioning establish
the benchmark used to evaluate CAGE.
% Here, \(\hat{p}_k(x_i)\) denotes the predicted probability assigned to class \(k\) for \(x_i\), and \(\theta\) denotes the trainable neural parameters. All trainable neural modules, including CodeBERT, the fusion layers, the AST value encoder, the cross-attention module, the residual feed-forward network, and the classification head, are optimized jointly. The LightGBM model is fitted separately and remains fixed during neural optimization. The detailed training parameters and optimization settings are reported in the experimental setup.
\section{Methodology}
\label{sec:methodology}

\subsection{Task and Framework}
\label{sec:task-framework}

Given two input code fragments \(c_1\) and \(c_2\), we denote their code pair by \(x=(c_1,c_2)\). The model predicts the clone relationship of \(x\) over a task-specific label space \(\mathcal{Y}=\{1,\ldots,K\}\), where \(K\) is the number of target classes. For the BigCloneBench (BCB) benchmark, the label space contains five categories: Non-clone, Type-1, Type-2, Type-3, and Type-4, yielding \(K=5\). The remaining datasets use a binary clone-detection setting with the labels clone and non-clone, yielding \(K=2\).

\begin{figure}[pos=H]
    \centering
    \includegraphics[width=\linewidth]{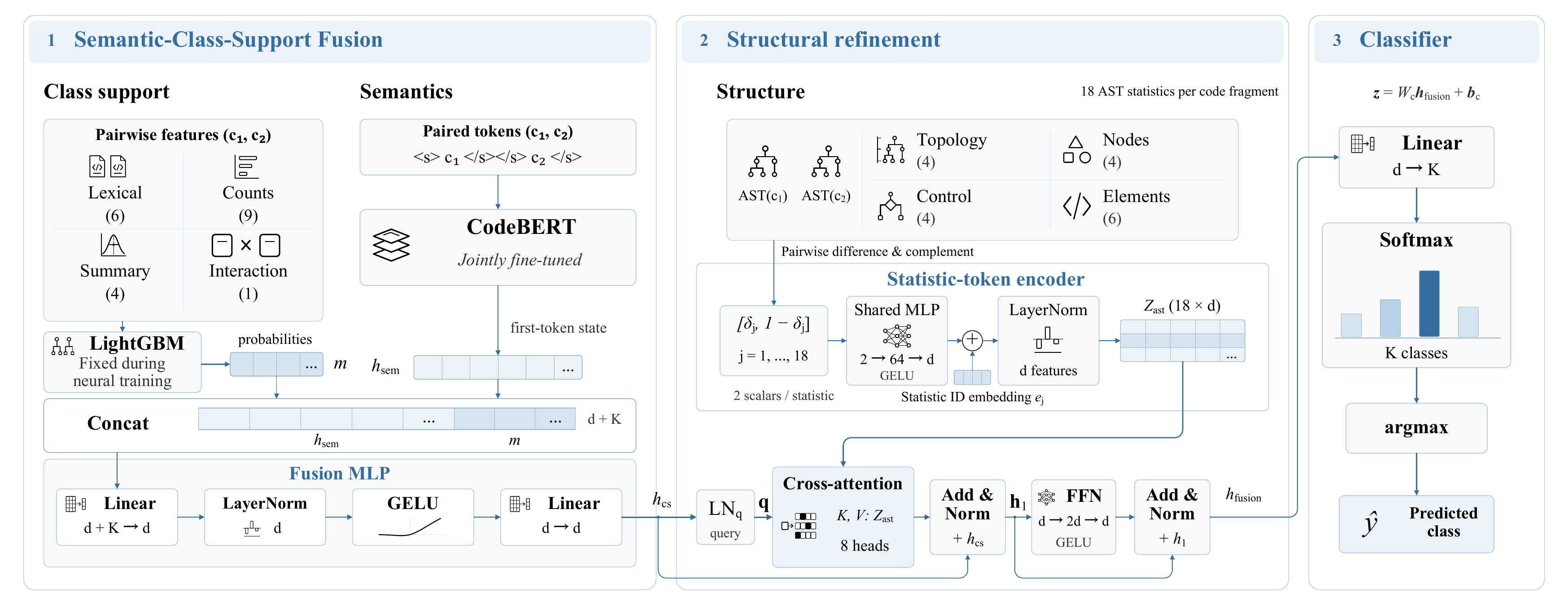}
    \caption{Overall architecture of CAGE.
    Explicit pairwise features are mapped to a class-support vector
    by LightGBM and fused with the CodeBERT semantic representation.
    The fused representation queries 18 AST-derived structural tokens
    through cross-attention. Residual refinement produces the
    representation used to classify the code pair into one of $K$ classes.
    LightGBM is fitted separately and remains fixed during neural training.}
    \label{fig:cage-architecture}
\end{figure}

CAGE is designed around three complementary evidence views: an explicit-feature view, a CodeBERT semantic view, and an AST-derived structural view. The explicit-feature view transforms pairwise code-comparison features into a class-support vector. The CodeBERT semantic view jointly encodes the two code fragments, yielding a semantic representation. The AST-derived structural view characterizes the pair using structural tokens derived from statistics of both code fragments. CAGE first combines the semantic representation with the class-support vector and then retrieves relevant structural evidence through cross-attention. The retrieved structural information is incorporated through a residual connection to form the final representation, which is passed to the classification head. The overall architecture is shown in Figure~\ref{fig:cage-architecture}.
\subsection{Multi-View Feature Extraction}
\label{sec:multi-view-extraction}

The three evidence views provide complementary information about each input code pair. We begin by extracting explicit comparison features, from which a class-support vector is derived; subsequently, AST-derived structural tokens are constructed and the CodeBERT semantic representation is obtained.

\subsubsection{Explicit Features and Class Support}
\label{sec:explicit-lightgbm}

Prior studies have constructed source-code metrics from multiple complementary dimensions to characterize the similarity between code fragments \cite{mayrand1996metrics}. Learning-based approaches further combine multiple similarity measures into feature vectors for classification \cite{Toma-main,sheneamer2021multiple}, while token overlap and frequency information motivate the use of explicit count and size features \cite{Sajnani2016SourcererCC}. Based on these complementary cues, we extract a compact 20-dimensional explicit feature vector \(\mathbf{x}_{\mathrm{exp}}(x)\) from each code pair \(x\). The features are organized into four evidence families: lexical similarity, token counts and size relations, similarity summary statistics, and cross-metric interactions. The explicit feature groups are summarized in Table~\ref{tab:lightgbm-features}, and their implementation is described in Section~\ref{app:lightgbm-branch} of Appendix~\ref{app:implementation-details}.

The Light Gradient Boosting Machine (LightGBM) \cite{ke2017lightgbm} maps the explicit feature vector to raw multiclass scores, which are converted into class-support values using the softmax function. Let \(z_k^{\mathrm{LGBM}}(\cdot)\) denote the raw LightGBM score for class \(k\), and let \(m_k(x)\) denote the support assigned to class \(k\) for code pair \(x\). The class-support vector is defined as
\begin{equation}
m_k(x)
=
\frac{
\exp\!\left(
z_k^{\mathrm{LGBM}}\!\left(\mathbf{x}_{\mathrm{exp}}(x)\right)
\right)
}{
\displaystyle
\sum_{j=1}^{K}
\exp\!\left(
z_j^{\mathrm{LGBM}}\!\left(\mathbf{x}_{\mathrm{exp}}(x)\right)
\right)
},
\qquad
k=1,\ldots,K.
\label{eq:cage-class-support}
\end{equation}

This procedure produces \(\mathbf{m}(x)=[m_1(x),\ldots,m_K(x)]\), whose elements sum to one. Each element represents class-level support derived from the explicit evidence. LightGBM is fitted using the training split only. For the training data, class-support vectors are generated through five-fold out-of-fold prediction, with the term frequency--inverse document frequency (TF-IDF) transformation fitted separately within each fold. For validation and test inference, the class-support vector is generated using a model fitted on the complete training split. The detailed protocol is provided in Appendix~\ref{app:lightgbm-branch}.

\subsubsection{AST-Derived Structural Tokens}
\label{sec:ast-tokens}

Prior metric-based and abstract syntax tree (AST)-based approaches characterize code fragments using source-code measurements and structural summaries \cite{mayrand1996metrics,jiang2007deckard,panchal2026metrics}. In CAGE, we parse each code fragment into a syntax tree and traverse both named and anonymous nodes. According to their structural roles, the 18 statistics are organized into four groups: global topology and scale, node composition and diversity, control-flow and exception-handling constructs, and program-element composition. The structural statistics are listed in Table~\ref{tab:ast-statistics}, and their pairwise encoding is described in Section~\ref{app:ast-branch} of Appendix~\ref{app:implementation-details}.

For the \(j\)-th statistic, \(a_j(c_1)\) and \(a_j(c_2)\) denote its values for the two code fragments, while \(\epsilon\) is a numerical stability term. The normalized difference is defined as \(\delta_j(x)=\min\left(1,\frac{|a_j(c_1)-a_j(c_2)|}{\max(|a_j(c_1)|,|a_j(c_2)|)+\epsilon}\right)\). We combine this difference with its complement \(1-\delta_j(x)\) to form a two-dimensional relation vector. A shared two-layer value encoder maps this vector to the model dimension, using the Gaussian error linear unit (GELU) activation between the linear layers and no activation after the final projection. The encoded value is then added to a learned statistic-specific identity embedding and normalized independently for each token. The resulting AST-derived structural-token matrix is defined as
\begin{equation}
\mathbf{Z}_{\mathrm{ast}}(x)
=
\left[
\mathrm{LN}_{\mathrm{tok}}
\left(
g_{\mathrm{val}}
\left(
[\delta_j(x),1-\delta_j(x)]
\right)
+
\mathbf{e}_j
\right)
\right]_{j=1}^{18}
\in\mathbb{R}^{18\times d}.
\label{eq:cage-ast-token-matrix}
\end{equation}

Here, \(g_{\mathrm{val}}\) denotes the shared value encoder, \(\mathbf{e}_j\) denotes the identity embedding of the \(j\)-th statistic, and \(\mathrm{LN}_{\mathrm{tok}}\) denotes per-token layer normalization.

\subsubsection{Contextual Semantic Representation}
\label{sec:semantic-representation}

To obtain a contextual semantic representation of each code pair, we use CodeBERT to jointly encode the two input fragments \cite{Feng2020CodeBERT}. CodeBERT is pretrained on programming-language--natural-language pairs and unimodal code data, enabling it to learn general-purpose representations for downstream code-related tasks. We therefore use CodeBERT as the semantic encoder to capture contextual relations between the two fragments. The fragments are organized according to the RoBERTa pair-input format \texttt{<s> code\_1 </s></s> code\_2 </s>}. Let \(\tau(\cdot)\) denote subword tokenization. The resulting input sequence is represented as \(\mathbf{t}=(\langle s\rangle,\tau(c_1),\langle/s\rangle,\langle/s\rangle,\tau(c_2),\langle/s\rangle)\). The repeated separator tokens delimit the two code fragments.

We use the last-layer hidden state at the initial special token as the semantic representation of the code pair, written as \(\mathbf{h}_{\mathrm{sem}}(x)=\mathrm{CodeBERT}(\mathbf{t})_{\langle s\rangle}\in\mathbb{R}^{d}\). Here, \(\mathrm{CodeBERT}(\mathbf{t})_{\langle s\rangle}\) denotes the last-layer hidden state at the position of the initial \(\langle s\rangle\) token, and \(d\) denotes the hidden dimension. CodeBERT is fully fine-tuned jointly with the other trainable components, while the detailed optimization settings are reported in the experimental setup.

\subsection{CAGE Fusion}
\label{sec:cage-fusion}

CAGE combines the semantic representation with the class-support vector before incorporating the AST-derived structural evidence. Specifically, the semantic representation and the class-support vector are concatenated as \(\mathbf{r}_{\mathrm{cs}}(x)=[\mathbf{h}_{\mathrm{sem}}(x);\mathbf{m}(x)]\), where \(\mathbf{r}_{\mathrm{cs}}(x)\) denotes the input to the fusion module. The resulting class-support-enhanced semantic representation is defined as
\begin{equation}
\mathbf{h}_{\mathrm{cs}}(x)
=
W_{2}^{\mathrm{fusion}}
\operatorname{GELU}
\left(
\mathrm{LN}_{\mathrm{cs}}
\left(
W_{1}^{\mathrm{fusion}}\mathbf{r}_{\mathrm{cs}}(x)
+
\mathbf{b}_{1}^{\mathrm{fusion}}
\right)
\right)
+
\mathbf{b}_{2}^{\mathrm{fusion}}.
\label{eq:cage-semantic-support-fusion}
\end{equation}

Here, \(W_{1}^{\mathrm{fusion}}\) and \(W_{2}^{\mathrm{fusion}}\) denote the fusion-layer weight matrices, \(\mathbf{b}_{1}^{\mathrm{fusion}}\) and \(\mathbf{b}_{2}^{\mathrm{fusion}}\) denote the corresponding bias vectors, and \(\mathrm{LN}_{\mathrm{cs}}\) denotes the normalization operation in the fusion module. The superscript \(\mathrm{fusion}\) distinguishes these parameters from those of the structural value encoder.

The class-support-enhanced semantic representation is used as a single query to retrieve relevant information from the 18 AST-derived structural tokens. Because these tokens correspond to unordered structural statistics rather than an ordered sequence, the single-query formulation avoids imposing an artificial positional structure while producing a fixed-dimensional structural summary for subsequent fusion.

We define the query as \(\mathbf{q}(x)=\mathrm{LN}_{q}(\mathbf{h}_{\mathrm{cs}}(x))\) and use \(\mathbf{Z}_{\mathrm{ast}}(x)\) as both the key and the value. Using multi-head attention (MHA) \cite{vaswani2017attention}, the cross-attention module produces the structural representation
\begin{equation}
\mathbf{u}_{\mathrm{ast}}(x)
=
\operatorname{MHA}
\left(
\mathbf{q}(x),
\mathbf{Z}_{\mathrm{ast}}(x),
\mathbf{Z}_{\mathrm{ast}}(x)
\right)
\in\mathbb{R}^{1\times d}.
\label{eq:cage-ast-cross-attention}
\end{equation}

For a single sample, the attention output has shape \(1\times d\). After removing the singleton query axis, it becomes a \(d\)-dimensional vector, and the corresponding batch shape changes from \([B,1,d]\) to \([B,d]\). The retrieved structural representation is then combined with the class-support-enhanced semantic representation through a residual connection. Specifically, let \(\mathbf{h}_{1}(x)=\mathrm{LN}_{1}\left(\mathbf{h}_{\mathrm{cs}}(x)+\mathbf{u}_{\mathrm{ast}}(x)\right)\), and define the final fused representation as \(\mathbf{h}_{\mathrm{fusion}}(x)=\mathrm{LN}_{2}\left(\mathbf{h}_{1}(x)+\operatorname{FFN}(\mathbf{h}_{1}(x))\right)\). Here, \(\mathbf{h}_{\mathrm{fusion}}(x)\) denotes the final fused representation, \(\mathrm{LN}_{1}\) and \(\mathrm{LN}_{2}\) denote layer-normalization operations, and \(\operatorname{FFN}\) denotes the feed-forward network (FFN). The FFN follows a \(d\rightarrow2d\rightarrow d\) architecture with GELU activation.

\subsection{Prediction and Training Objective}
\label{sec:prediction-training-objective}

The final fused representation is mapped to a probability distribution over the \(K\) target classes through a classification head:
\begin{equation}
\hat{\mathbf{p}}(x)
=
\operatorname{softmax}
\left(
W_c\mathbf{h}_{\mathrm{fusion}}(x)
+
\mathbf{b}_c
\right),
\label{eq:cage-prediction-distribution}
\end{equation}
where \(W_c\) and \(\mathbf{b}_c\) denote the classification-head weight matrix and bias vector, respectively. The predicted label is the class with the highest probability, namely \(\hat{y}(x)=\arg\max_{k\in\{1,\ldots,K\}}\hat{p}_k(x)\).

The neural components are optimized using unweighted cross-entropy with uniform label smoothing \cite{szegedy2016rethinking}. For a training set containing \(n\) code pairs, let \(x_i\) denote the \(i\)-th code pair and \(y_i\in\{1,\ldots,K\}\) its ground-truth label. The smoothed target for class \(k\) is defined as \(\tilde{y}_{ik}=(1-\alpha)\mathbb{I}[y_i=k]+\alpha/K\), where \(\alpha=0.1\) and \(\mathbb{I}[\cdot]\) is the indicator function. The training objective is
\begin{equation}
\mathcal{L}_{\mathrm{CE}}(\theta)
=
-\frac{1}{n}
\sum_{i=1}^{n}
\sum_{k=1}^{K}
\tilde{y}_{ik}
\log \hat{p}_k(x_i).
\label{eq:cage-training-loss}
\end{equation}

Here, \(\hat{p}_k(x_i)\) denotes the predicted probability assigned to class \(k\) for \(x_i\), and \(\theta\) denotes the trainable neural parameters. All trainable neural modules, including CodeBERT, the fusion layers, the AST value encoder, the cross-attention module, the residual FFN, and the classification head, are optimized jointly. The class-support model is fitted separately and remains fixed during neural optimization. The detailed training parameters and optimization settings are reported in the experimental setup.

\section{Experiments}
\label{sec:experiments}

To evaluate the effectiveness and practical utility of CAGE, we conduct a series of experiments on the primary BCB benchmark and two additional clone-detection datasets, OJClone and GCJ.

\subsection{Research Questions}
\label{sec:research-questions}

\textbf{RQ1: How effective is CAGE for fine-grained code clone detection compared with representative baseline methods?}

This question evaluates CAGE's overall and class-wise performance in jointly distinguishing among Non-clone and Type-1--Type-4 pairs on BCB.

\textbf{RQ2: How do class support and AST-derived structural evidence complement semantic representations in CAGE, and how does their integration affect fine-grained code clone detection?}

This question examines the contributions of class support and structural evidence to overall and class-wise performance, and evaluates how fusion order and alternative integration strategies affect the results.

\textbf{RQ3: How does CAGE perform on OJClone and GCJ when separately trained for binary clone detection under their respective partitioning protocols?}

To assess CAGE's performance beyond the primary BCB setting, RQ3 evaluates it on two binary clone-detection datasets, OJClone and GCJ. A separate model is trained on each dataset, using source-program-disjoint and problem-disjoint partitions, respectively.

\subsection{Experimental Setup}
\label{sec:experimental-setup}

\subsubsection{Datasets and Partitioning Protocols}
\label{sec:datasets-protocols}

A separate CAGE model is trained for each dataset. BCB is evaluated under a five-class clone-type classification setting, whereas OJClone and GCJ are evaluated under a binary clone-detection setting. The two binary benchmarks differ in programming language and in how related code fragments are distributed across the training, validation, and test partitions. To reduce potential information leakage between training and evaluation data, we apply a partitioning protocol that respects the underlying organization of each dataset.

For the BCB benchmark, we use identity-aware partitioning to reduce the possibility that code fragments from the same underlying identity group appear in different partitions. For OJClone, we use a source-program-disjoint partition, in which code pairs derived from the same source program are assigned to a single partition. For GCJ, we use a problem-disjoint partition, ensuring that solutions associated with the same programming problem do not cross the training, validation, and test partitions.

\begin{table*}[t]
\centering
\begin{threeparttable}
\caption{Datasets and class-wise pair counts for the fixed experimental splits.}
\label{tab:dataset-summary}
\small
\setlength{\tabcolsep}{4pt}
\renewcommand{\arraystretch}{1.12}

\begin{tabular*}{0.6\textwidth}{@{\extracolsep{\fill}}lclrrr@{}}
\toprule
\multirow{2}{*}{\textbf{Dataset}}
& \multirow{2}{*}{\textbf{Lang.}}
& \multirow{2}{*}{\textbf{Class}}
& \multicolumn{3}{c}{\textbf{Number of pairs}} \\
\cmidrule(lr){4-6}
& & & \textbf{Train} & \textbf{Val.} & \textbf{Test} \\
\midrule
\multirow{6}{*}{BCB}
& \multirow{6}{*}{Java}
& Non-clone & 840 & 120 & 240 \\
& & Type-1 & 679 & 97 & 194 \\
& & Type-2 & 403 & 58 & 115 \\
& & Type-3\tnote{a} & 840 & 120 & 240 \\
& & Type-4 & 345 & 41 & 80 \\
\cmidrule(l){3-6}
& & \textbf{Total}
& \textbf{3,107} & \textbf{436} & \textbf{869} \\
\midrule
\multirow{3}{*}{OJClone}
& \multirow{3}{*}{C}
& Non-clone & 200,000 & 20,000 & 40,000 \\
& & Clone & 200,000 & 20,000 & 40,000 \\
\cmidrule(l){3-6}
& & \textbf{Total}
& \textbf{400,000} & \textbf{40,000} & \textbf{80,000} \\
\midrule
\multirow{3}{*}{GCJ}
& \multirow{3}{*}{Java}
& Non-clone & 237,861 & 8,492 & 24,826 \\
& & Clone & 237,861 & 4,874 & 31,790 \\
\cmidrule(l){3-6}
& & \textbf{Total}
& \textbf{475,722} & \textbf{13,366} & \textbf{56,616} \\
\bottomrule
\end{tabular*}

\vspace{2pt}
\begin{tablenotes}[flushleft]
\footnotesize
\item[a] Type-3 aggregates VST3, ST3, and MT3.
Each subtype contains 280 training, 40 validation, and 80 test pairs.
\end{tablenotes}
\end{threeparttable}
\end{table*}

Figure~\ref{fig:data-processing-flow} illustrates the overall dataset construction procedure, which comprises candidate processing, label assignment, deduplication, identity grouping, and partitioning. The datasets, task formulations, partitioning protocols, and corresponding numbers of code pairs are summarized in Table~\ref{tab:dataset-summary}.

\subsubsection{Metrics and Evaluation Protocol}
\label{sec:metrics-protocol}

For a single-label classification task with $K$ classes, let $n_k$ denote the number of examples in class $k$, and let $N=\sum_{k=1}^{K}n_k$. Let $F1_k$ and $R_k$ denote the one-versus-rest F1 and recall for class $k$. We use Macro-F1 as the primary metric and report Weighted-F1, Macro-Recall, and Accuracy:
$\mathrm{Macro\mbox{-}F1}=\frac{1}{K}\sum_{k=1}^{K}F1_k$,
$\mathrm{Weighted\mbox{-}F1}=\sum_{k=1}^{K}\frac{n_k}{N}F1_k$,
$\mathrm{Macro\mbox{-}Recall}=\frac{1}{K}\sum_{k=1}^{K}R_k$, and
$\mathrm{Accuracy}=\frac{\text{number of correct predictions}}{N}$.
Macro-F1 weights classes equally, whereas Weighted-F1 weights them by support; Macro-Recall summarizes recall across classes. In the binary results, Clone-P, Clone-R, and Clone-F1 denote precision, recall, and F1, respectively, with Clone treated as the positive class. For single-label classification, Weighted-Recall is equivalent to Accuracy and is therefore not reported separately.

The BCB baseline comparisons and ablation experiments use ten random seeds (2029--2038), and results are reported as the mean and sample standard deviation. For matched ablation comparisons, we use two-sided paired $t$-tests and adjust the resulting $p$-values using Holm's step-down procedure \cite{holm1979simple}.
\subsubsection{Training Configuration}
\label{sec:training-configuration}

CAGE is trained for five epochs using AdamW
\cite{loschchilov2019adamw} with a batch size of 32. The CodeBERT encoder and the AST value encoder are optimized with a learning rate of $2\times10^{-5}$, whereas the remaining fusion modules and the classification head use a learning rate of $1\times10^{-4}$. An 80-step linear warmup is followed by linear learning-rate decay. The checkpoint achieving the highest validation Macro-F1 is selected for final evaluation. All experiments are conducted on three NVIDIA GeForce RTX 3090 GPUs. CAGE implementation and reproducibility details are provided in Appendix~\ref{app:implementation-details}, with training settings in Section~\ref{app:training-configuration}.

\subsection{Baseline Models}
\label{sec:baseline-models}

CAGE is compared with representative baselines spanning AST-based models, token-similarity methods, pretrained code encoders, and neural architectures. Within the fine-grained BCB evaluation, all baselines are adapted to the BCB label space, which comprises Non-clone, Type-1, Type-2, Type-3, and Type-4. When necessary, the original task-specific prediction head or output layer is replaced with a classifier for the target label space.

Toma represents the token-similarity baseline, using six token-level features, namely Jaccard, Dice, Jaro, Jaro-Winkler, Levenshtein distance, and Levenshtein ratio, with its classifier adapted to predict the target categories. PLBART and CodeT5 retain their pretrained sequence-modeling architectures and model-specific subword tokenization procedures, while their task-specific classification heads are adapted to the target label space. AST-T5 Base~\cite{gong2024astt5} retains its pretrained encoder--decoder and model-specific tokenizer, scoring classes by the conditional log-likelihoods of digit-plus-end-of-sequence (EOS) label sequences while fine-tuning all pretrained parameters. GraphCodeBERT preserves its data-flow representation and graph-guided attention mechanism, with only its task-specific prediction layer adapted to the target label space. UniXcoder retains its pretrained code encoder and model-specific input representation, while its prediction head is adapted to the target label space. CodeBERT serves as a pretrained code-encoder baseline, retaining its pretrained encoder and using an adapted classification head. All adapted baselines are trained and evaluated on the same BCB partitions under an identical label definition and evaluation protocol.

For the OJClone and GCJ binary evaluations, we configure each baseline as a binary clone-detection model. Toma combines its six token-level similarity features with a Random Forest classifier, while PLBART, CodeT5, GraphCodeBERT, and CodeBERT use binary classification heads. UniXcoder uses pairwise code representations and cosine similarity for binary scoring. AST-T5 Base applies the same likelihood-based scoring to its two binary label sequences. Throughout these evaluations, we retain the model-specific tokenization strategies, input-length limits, optimization settings, batch sizes, and training schedules, while adapting the target output space and dataset interface to each binary benchmark.
\subsection{RQ1: Comparative Performance in Fine-Grained Code Clone Detection}
\label{sec:rq1}

RQ1 evaluates CAGE against representative baselines on BCB,
examining both overall performance and the clone-type distinctions
underlying the observed differences.

\paragraph{\textbf{CAGE leads the overall comparison.}}

As shown in Table~\ref{tab:rq1-overall}, CAGE achieves the highest
mean Macro-F1, Weighted-F1, Accuracy, and Macro-Recall among the
evaluated models. Its Macro-F1 reaches 88.64\%, exceeding
UniXcoder, the strongest baseline on this metric, by
5.27 percentage points (pp). The corresponding accuracy is
90.09\%, compared with 87.55\% for UniXcoder. CAGE also exceeds
CodeBERT by 13.93 pp in Macro-F1. We next examine the
class-wise results to identify where these overall differences
are most pronounced.

\begin{table*}[t]
    \centering
    \caption{Overall performance on BCB
    (\%, mean $\pm$ standard deviation over ten runs).}
    \label{tab:rq1-overall}
    \small
    \setlength{\tabcolsep}{6pt}
    \begin{tabular}{lrrrr}
        \toprule
        Model & Macro-F1 & Weighted-F1 & Accuracy & Macro-Recall \\
        \midrule
        Toma
        & $55.55 \pm 0.51$ & $63.27 \pm 0.44$
        & $67.94 \pm 0.49$ & $60.68 \pm 0.42$ \\
        PLBART
        & $70.80 \pm 7.55$ & $73.64 \pm 8.66$
        & $74.36 \pm 7.19$ & $74.17 \pm 5.41$ \\
        CodeT5
        & $79.14 \pm 4.37$ & $84.73 \pm 2.57$
        & $86.12 \pm 1.88$ & $78.19 \pm 3.88$ \\
        AST-T5 Base
        & $77.79 \pm 6.61$ & $80.84 \pm 7.29$
        & $81.35 \pm 6.97$ & $79.19 \pm 4.60$ \\
        GraphCodeBERT
        & $77.94 \pm 2.88$ & $84.05 \pm 1.53$
        & $85.67 \pm 0.95$ & $77.23 \pm 2.23$ \\
        UniXcoder
        & $83.37 \pm 3.19$ & $87.01 \pm 2.30$
        & $87.55 \pm 2.19$ & $81.84 \pm 2.72$ \\
        CodeBERT
        & $74.71 \pm 3.12$ & $80.48 \pm 3.27$
        & $81.75 \pm 3.61$ & $74.62 \pm 2.93$ \\
        \textbf{CAGE}
        & $\mathbf{88.64 \pm 2.05}$
        & $\mathbf{90.11 \pm 1.96}$
        & $\mathbf{90.09 \pm 1.95}$
        & $\mathbf{89.44 \pm 1.40}$ \\
        \bottomrule
    \end{tabular}
\end{table*}

\paragraph{\textbf{CAGE better distinguishes Type-1 and Type-2.}}

Table~\ref{tab:rq1-classwise} shows that CAGE achieves the highest
mean F1 for all four clone types. For Type-1 and Type-2,
the prediction results reveal improvements in both the precision
of class assignments and the separation of these two categories.

\begin{table*}[t]
    \centering
    \caption{Class-wise F1 on BCB
    (\%, mean $\pm$ standard deviation over ten runs).}
    \label{tab:rq1-classwise}
    \small
    \setlength{\tabcolsep}{6pt}
    \begin{tabular}{lrrrrr}
        \toprule
        Model & Non-clone & Type-1 & Type-2 & Type-3 & Type-4 \\
        \midrule
        Toma
        & $68.61 \pm 1.16$ & $74.47 \pm 0.07$
        & $0.00 \pm 0.00$ & $83.07 \pm 0.47$
        & $51.60 \pm 1.66$ \\
        PLBART
        & $52.81 \pm 27.81$ & $94.31 \pm 0.70$
        & $83.09 \pm 1.44$ & $84.74 \pm 2.86$
        & $39.06 \pm 10.30$ \\
        CodeT5
        & $99.17 \pm 0.00$ & $90.60 \pm 1.36$
        & $75.82 \pm 1.64$ & $82.03 \pm 2.04$
        & $48.07 \pm 17.61$ \\
        AST-T5 Base
        & $72.33 \pm 22.96$ & $96.84 \pm 0.17$
        & $87.99 \pm 1.06$ & $84.04 \pm 2.31$
        & $47.74 \pm 11.16$ \\
        GraphCodeBERT
        & $\mathbf{99.52 \pm 0.10}$ & $92.45 \pm 0.24$
        & $78.06 \pm 1.49$ & $79.16 \pm 1.36$
        & $40.52 \pm 13.86$ \\
        UniXcoder
        & $98.48 \pm 2.89$ & $92.51 \pm 0.53$
        & $79.44 \pm 1.85$ & $82.36 \pm 2.12$
        & $64.05 \pm 12.08$ \\
        CodeBERT
        & $87.19 \pm 7.35$ & $94.39 \pm 0.42$
        & $80.82 \pm 1.87$ & $78.22 \pm 3.91$
        & $32.92 \pm 5.73$ \\
        \textbf{CAGE}
        & $88.82 \pm 5.05$
        & $\mathbf{99.64 \pm 0.13}$
        & $\mathbf{89.69 \pm 2.24}$
        & $\mathbf{88.39 \pm 1.23}$
        & $\mathbf{76.64 \pm 5.28}$ \\
        \bottomrule
    \end{tabular}
\end{table*}

Type-1 recall is approximately 99\% across the evaluated models,
while CAGE achieves 99.79\% precision compared with 86.64\%
for UniXcoder. Its Type-1 advantage therefore reflects more
precise class assignments while maintaining high recall.
For Type-2, CAGE improves both recall and precision, reaching
95.74\% and 84.51\%, respectively, compared with 76.70\% and
82.70\% for UniXcoder. The error distribution further shows that
only 0.26\% of true Type-2 pairs are assigned to Type-1 by CAGE,
compared with 12.35\% by UniXcoder. These results demonstrate
a clearer distinction between the two clone categories.
By contrast, Toma obtains zero Type-2 F1, primarily because
its token-type features discard identifier and literal values,
leading to confusion between Type-2 and Type-1.

\paragraph{\textbf{The most pronounced advantage is observed in Type-4 classification performance.}}

Among the pretrained neural baselines,
Type-4 has lower F1 than the other clone types.
CAGE achieves 76.64\% Type-4 F1, exceeding UniXcoder,
the strongest baseline for this category, by 12.59 pp.
This is its largest class-wise margin over the best
corresponding baseline in Table~\ref{tab:rq1-classwise}.

The prediction profiles clarify this advantage.
CAGE achieves 78.13\% Type-4 recall compared with 49.88\%
for UniXcoder, although its precision is lower
(76.45\% versus 90.88\%).
Across runs, CAGE assigns 12.50\% of true Type-4 pairs to
Type-3, compared with 48.88\% for UniXcoder.
In the reverse direction, only 0.50\% of true Type-3 pairs
are assigned to Type-4 by CAGE.
Thus, CAGE identifies a larger proportion of Type-4 pairs
while making few Type-3-to-Type-4 errors.

This improvement is accompanied by a Non-clone trade-off.
CAGE's Non-clone F1 is 88.82\%, compared with 98.48\% for
UniXcoder and 99.52\% for GraphCodeBERT.
CAGE assigns 8.42\% of true non-clone pairs to Type-4 and
8.38\% to Type-3; the corresponding UniXcoder rates are
1.46\% and 1.00\%.
These errors identify the separation of non-clones from
Type-3 and Type-4 as a remaining limitation.

\begin{rqanswer}{RQ1}
\noindent
Among the baseline models in Table~\ref{tab:rq1-classwise}, CAGE attains the highest mean F1 across all four clone types, exhibiting its largest margin over the strongest corresponding baseline on Type-4. CAGE likewise records the highest mean Macro-F1 in Table~\ref{tab:rq1-overall}.
These results support CAGE's effectiveness in distinguishing
clone types, providing information beyond the clone-versus-non-clone
decisions produced by binary detection.
\end{rqanswer}
\subsection{RQ2: Contributions of Evidence Views and Their Integration}
\label{sec:rq2}

Building on RQ1, RQ2 examines how class support and AST-derived
structural evidence complement semantic representations, and
how their integration affects fine-grained clone classification.

\begin{table*}[t]
\centering
\caption{Complete ablation results on the BCB test set.
All values are percentages, reported as mean $\pm$ sample
standard deviation over ten seeds; bold indicates the highest
mean in each column.}
\label{tab:rq2-ablation}
\scriptsize
\resizebox{\textwidth}{!}{%
\begin{tabular}{lccccccc}
\toprule
\textbf{Variant}
& \textbf{Non-clone F1}
& \textbf{Type-1 F1}
& \textbf{Type-2 F1}
& \textbf{Type-3 F1}
& \textbf{Type-4 F1}
& \textbf{Macro-F1}
& \textbf{Weighted-F1} \\
\midrule
\textbf{CAGE}
& $88.82 \pm 5.05$
& $99.64 \pm 0.13$
& $89.69 \pm 2.24$
& $\mathbf{88.39 \pm 1.23}$
& $\mathbf{76.64 \pm 5.28}$
& $\mathbf{88.64 \pm 2.05}$
& $\mathbf{90.11 \pm 1.96}$ \\
\midrule
w/o class support
& $\mathbf{93.70 \pm 1.70}$
& $93.96 \pm 0.48$
& $80.43 \pm 2.14$
& $79.74 \pm 1.60$
& $55.69 \pm 9.33$
& $80.70 \pm 2.10$
& $84.65 \pm 1.43$ \\
w/o AST
& $90.44 \pm 8.96$
& $98.36 \pm 1.24$
& $89.50 \pm 2.15$
& $86.49 \pm 2.31$
& $62.09 \pm 12.00$
& $85.38 \pm 4.19$
& $88.38 \pm 3.65$ \\
\midrule
AST-first
& $91.99 \pm 2.14$
& $93.85 \pm 0.95$
& $83.46 \pm 1.31$
& $81.85 \pm 2.01$
& $64.15 \pm 7.04$
& $83.06 \pm 2.00$
& $85.92 \pm 1.60$ \\
AST-Concat
& $83.00 \pm 7.32$
& $99.59 \pm 0.25$
& $89.02 \pm 1.01$
& $84.87 \pm 3.34$
& $68.86 \pm 6.48$
& $85.07 \pm 3.29$
& $86.72 \pm 3.38$ \\
Uniform pooling
& $84.30 \pm 10.35$
& $99.28 \pm 0.66$
& $\mathbf{90.81 \pm 0.88}$
& $85.50 \pm 3.84$
& $69.77 \pm 7.28$
& $85.93 \pm 3.96$
& $87.50 \pm 4.25$ \\
ML-late-fusion
& $90.43 \pm 6.57$
& $92.92 \pm 1.68$
& $79.97 \pm 2.86$
& $78.02 \pm 6.29$
& $50.86 \pm 5.66$
& $78.44 \pm 3.68$
& $82.53 \pm 4.30$ \\
\midrule
CodeBERT
& $87.19 \pm 7.35$
& $94.39 \pm 0.42$
& $80.82 \pm 1.87$
& $78.22 \pm 3.91$
& $32.92 \pm 5.73$
& $74.71 \pm 3.12$
& $80.48 \pm 3.27$ \\
LightGBM-only
& $56.33 \pm 2.04$
& $\mathbf{99.74 \pm 0.00}$
& $89.96 \pm 1.20$
& $84.21 \pm 1.39$
& $53.31 \pm 1.83$
& $76.71 \pm 0.71$
& $77.89 \pm 0.85$ \\
AST-only
& $48.37 \pm 2.80$
& $69.42 \pm 0.79$
& $0.00 \pm 0.00$
& $77.29 \pm 1.75$
& $22.65 \pm 0.75$
& $43.55 \pm 0.69$
& $52.29 \pm 0.89$ \\
\bottomrule
\end{tabular}%
}
\vspace{3pt}

\begin{minipage}{\textwidth}
\footnotesize
\textit{Notes.}
Single-view controls retain only the semantic representation
(CodeBERT), explicit pairwise features (LightGBM-only),
or 36 AST-derived pairwise features (AST-only).
Component-removal variants either omit the class-support vector (w/o class support) or the AST-derived structural evidence (w/o AST).
AST-first reverses fusion order, whereas AST-Concat substitutes concatenation and a multilayer perceptron (MLP) for AST cross-attention.
Uniform pooling replaces AST cross-attention with mean pooling
over AST feature tokens.
Late class-support fusion concatenates class-support probabilities with
the semantic--AST representation at the final classifier.
Macro-F1 differences are paired by seed, with pointwise 95\%
confidence intervals (CIs).
Significance is assessed using two-sided paired $t$-tests with
Holm correction across nine comparisons.
\end{minipage}
\end{table*}

\paragraph{\textbf{Complementary contributions vary across classes.}}

\begin{figure}[pos=H]
    \centering
    \begin{minipage}[t]{0.49\linewidth}
        \vspace{0pt}
        \includegraphics[width=\linewidth]
        {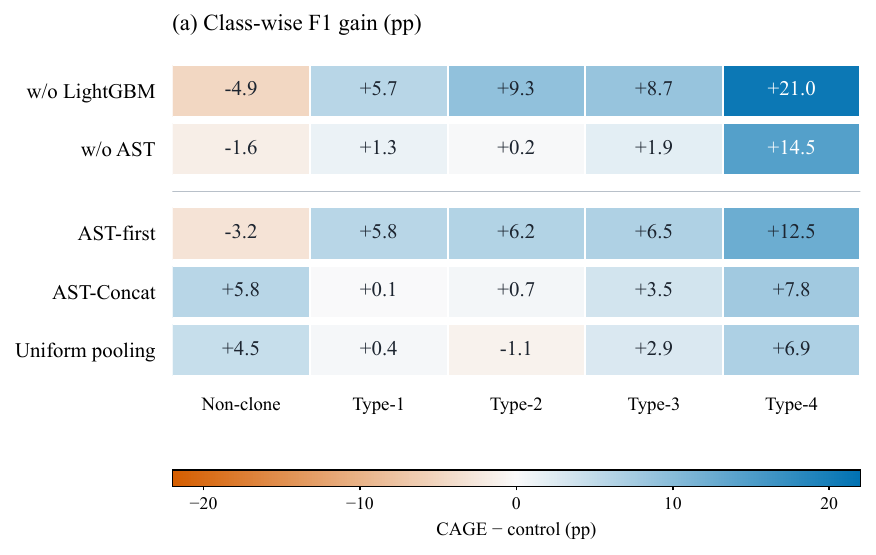}
    \end{minipage}\hfill
    \begin{minipage}[t]{0.49\linewidth}
        \vspace{0pt}
        \includegraphics[width=\linewidth]
        {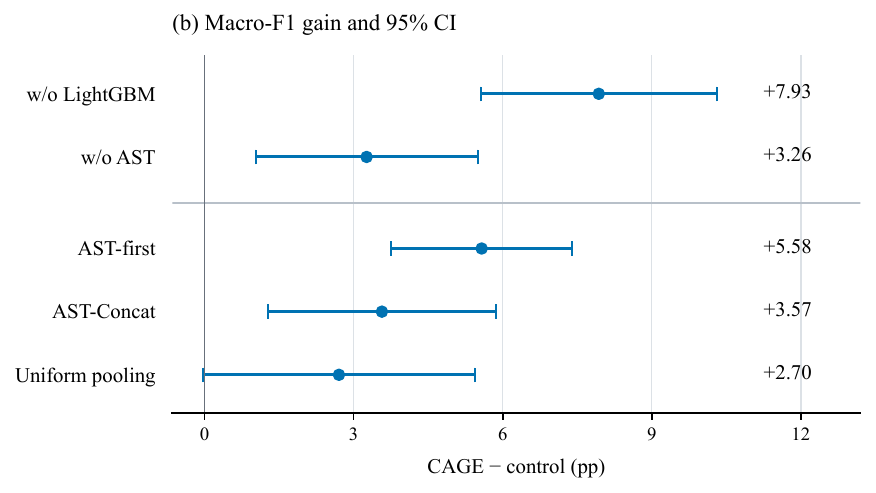}
    \end{minipage}
    \caption{Core component and fusion contrasts over ten seeds.
    (a) Mean class-wise F1 differences, CAGE minus control.
    (b) Paired Macro-F1 gains with pointwise 95\% $t$ CIs.}
    \label{fig:rq2-contributions}
\end{figure}

The integrated model outperforms all single-view controls in
Table~\ref{tab:rq2-ablation}, achieving 88.64\% Macro-F1 compared
with 76.71\% for the strongest single-view model, LightGBM-only.
Figure~\ref{fig:rq2-contributions}(b) quantifies the component
contributions: removing class support lowers Macro-F1 by
7.93 percentage points (pp; 95\% CI [5.56, 10.30]), whereas
removing AST lowers it by 3.26~pp ([1.03, 5.50]); both
differences remain significant after Holm correction.
Class support thus contributes the larger aggregate gain,
while AST complements the integrated model despite its
limited standalone performance (43.55\% Macro-F1).

As shown in Table~\ref{tab:rq2-ablation} and
Figure~\ref{fig:rq2-contributions}(a), class support improves
F1 across Type-1--Type-4, whereas the gain from AST is
concentrated in Type-4.
Adding AST raises Type-4 F1 from 62.09\% to 76.64\%;
adding class support raises it from 55.69\% to 76.64\%.
The corresponding Non-clone F1 scores decline from 90.44\%
and 93.70\%, respectively, to 88.82\%.
Class-wise metrics computed from the test predictions and
averaged across ten seeds show that Type-4 recall increases
from 53.38\% without AST and 39.50\% without class support
to 78.13\% in CAGE, accompanied by lower Type-4 precision.

\paragraph{\textbf{Prediction changes clarify the trade-off.}}

\begin{figure}[pos=H]
    \centering
    \begin{minipage}[t]{0.49\linewidth}
        \vspace{0pt}
        \includegraphics[width=\linewidth]
        {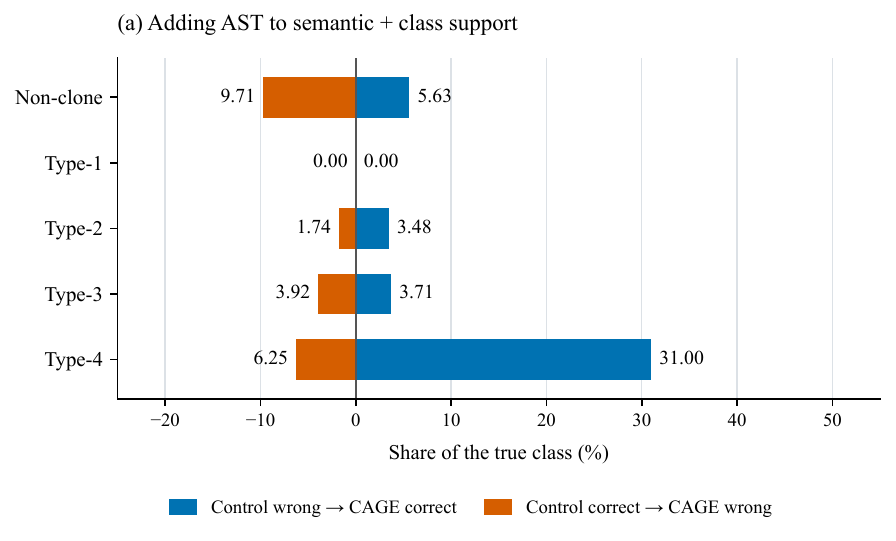}
    \end{minipage}\hfill
    \begin{minipage}[t]{0.49\linewidth}
        \vspace{0pt}
        \includegraphics[width=\linewidth]
        {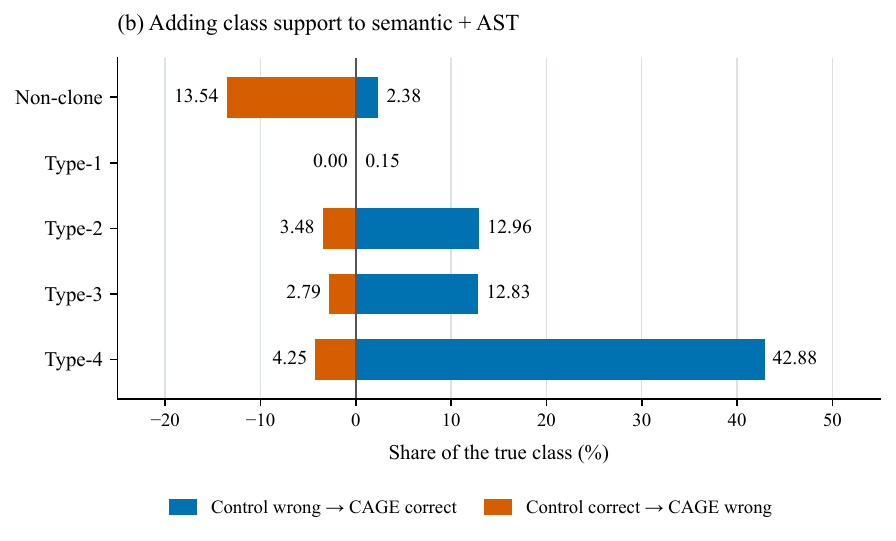}
    \end{minipage}
    \caption{Paired prediction changes after adding
    (a) AST-derived structural evidence to the semantic--support
    model and (b) class support to the semantic--structural model.
    Blue bars show corrected errors; orange bars show introduced
    errors. Values are mean percentages of each true class over
    ten seeds; corrected minus introduced equals the recall
    change in pp.}
    \label{fig:rq2-transitions}
\end{figure}

To identify the errors underlying this precision--recall
shift, we align CAGE's predictions with each component-removal
control for the same test pair and seed.
As shown in Figure~\ref{fig:rq2-transitions}(a), adding AST
corrects errors on 31.00\% of true Type-4 pairs and introduces
errors on 6.25\%, yielding a net recall gain of 24.75~pp.
A further breakdown of these corrected cases by their previous
predicted labels shows that 24.00\% of all true Type-4 pairs
were previously classified as Type-3 and 7.00\% as Non-clone.
Figure~\ref{fig:rq2-transitions}(b) shows a larger Type-4
improvement from class support: 42.88\% of true Type-4 pairs
are corrected and 4.25\% become incorrect, producing a net
recall gain of 38.63~pp.
Its additional net corrections in Type-2 and Type-3 are
consistent with the broader class-wise gains in
Figure~\ref{fig:rq2-contributions}(a).
In both comparisons, newly introduced Non-clone errors
exceed corrections.
Examining the predicted labels of these newly misclassified
pairs shows that all are assigned to Type-3 or Type-4.
These error shifts explain the aggregate pattern: gains in
Type-4 and other clone categories outweigh the Non-clone loss
when F1 is averaged across classes.

\paragraph{\textbf{Fusion order and operation affect performance.}}

The complementary benefits of class support and structural
evidence also depend on how they are integrated with semantic
representations.
As shown in Figure~\ref{fig:rq2-contributions}(b), reversing
the fusion blocks (AST-first) lowers Macro-F1 by 5.58~pp
relative to CAGE (95\% CI [3.75, 7.40]), with the difference
remaining significant after Holm correction.
Introducing class support only at the final classifier
(ML-late-fusion) also reduces performance: its Macro-F1 is
78.44\%, compared with 88.64\% for CAGE
(Table~\ref{tab:rq2-ablation}).
Both comparisons support integrating class support with
semantic representations before incorporating AST-derived
structural evidence.

Beyond fusion order, the AST-Concat comparison examines
how structural evidence is incorporated.
This variant retains CAGE's fusion order but replaces AST
cross-attention with concatenation followed by an MLP,
reducing Macro-F1 by 3.57~pp (95\% CI [1.28, 5.86]).
This difference also remains significant after Holm correction.
Together, these results favor fusing semantic representations
with class support before integrating structural evidence
through cross-attention among the tested configurations.
\subsection{RQ3: Effectiveness on Additional Binary Clone Detection Datasets}
\label{sec:rq3}

To complement the fine-grained evaluation, we assess CAGE on binary
clone detection using OJClone (C) and GCJ (Java),
with training and evaluation conducted independently on each dataset.
Table~\ref{tab:cross-dataset-comparison} summarizes the results.

\begin{table*}[t]
\centering
\caption{Binary clone detection performance (\%). The best and
second-best values within each dataset are shown in bold and
underlined, respectively. ``---'' indicates that the model is not applicable to the corresponding dataset.}
\label{tab:cross-dataset-comparison}
\small
\setlength{\tabcolsep}{8pt}
\renewcommand{\arraystretch}{1.12}
\begin{tabular}{lrrrrr}
\toprule
\multicolumn{6}{l}{\textbf{(a) OJClone (C)}} \\
\midrule
\textbf{Model}
& \textbf{Clone-P}
& \textbf{Clone-R}
& \textbf{Clone-F1}
& \textbf{Macro-F1}
& \textbf{Accuracy} \\
\midrule
Toma
& --- & --- & --- & --- & --- \\
PLBART
& --- & --- & --- & --- & --- \\
CodeT5
& 80.85 & 88.18 & 84.36 & 83.62 & 83.65 \\
AST-T5 Base
& \textbf{97.51} & \textbf{95.90} & \textbf{96.70}
& \textbf{96.72} & \textbf{96.73} \\
GraphCodeBERT
& --- & --- & --- & --- & --- \\
UniXcoder
& \underline{94.84} & 78.32 & 85.79 & 86.93 & 87.03 \\
CodeBERT
& 88.11 & 81.23 & 84.53 & 85.11 & 85.13 \\
\textbf{CAGE}
& 94.72 & \underline{93.32} & \underline{94.01}
& \underline{94.06} & \underline{94.06} \\
\midrule
\multicolumn{6}{l}{\textbf{(b) GCJ (Java)}} \\
\midrule
\textbf{Model}
& \textbf{Clone-P}
& \textbf{Clone-R}
& \textbf{Clone-F1}
& \textbf{Macro-F1}
& \textbf{Accuracy} \\
\midrule
Toma
& \underline{74.60} & 61.75 & 67.57
& \underline{66.70} & 66.72 \\
PLBART
& 68.88 & 65.34 & 67.06 & 63.64 & 63.96 \\
CodeT5
& 60.41 & 69.34 & 64.56 & 55.37 & 57.26 \\
AST-T5 Base
& 65.08 & \underline{93.04} & 76.58 & 63.17 & 68.05 \\
GraphCodeBERT
& 63.53 & 78.94 & 70.40 & 60.04 & 62.73 \\
UniXcoder
& 65.03 & \textbf{97.07} & \underline{77.88}
& 63.15 & \underline{69.04} \\
CodeBERT
& 65.06 & 38.75 & 48.57 & 53.42 & 53.92 \\
\textbf{CAGE}
& \textbf{83.14} & 83.44 & \textbf{83.29}
& \textbf{80.90} & \textbf{81.20} \\
\bottomrule
\end{tabular}
\end{table*}

\paragraph{\textbf{Performance on OJClone.}}
As shown in Table~\ref{tab:cross-dataset-comparison}(a), CAGE achieves
a Macro-F1 of 94.06\%, exceeding UniXcoder, CodeBERT, and CodeT5
by 7.13, 8.95, and 10.44 percentage points, respectively.
Its clone F1 and accuracy reach 94.01\% and 94.06\%, ranking second
among the reported models.
The comparison with UniXcoder clarifies the improvement:
CAGE maintains nearly identical clone precision
(94.72\% versus 94.84\%) while increasing recall from 78.32\%
to 93.32\%.
CAGE therefore identifies a larger proportion of true clones
while preserving a comparable proportion of correct positive
predictions.

AST-T5 Base achieves the highest OJClone Macro-F1 at 96.72\%,
placing CAGE 2.66 percentage points behind.
This gap is accompanied by substantially different resource
requirements.
CAGE uses 130.63 million active neural parameters, compared with
277.84 million for AST-T5 Base, a reduction of 53.0\%.
On the full OJClone test set of 80,000 pairs, CAGE records a
peak inference memory of 1.050~GB, compared with 1.828~GB for
AST-T5 Base. Total inference time is 344.46~s for CAGE and
711.77~s for AST-T5 Base, a reduction of 51.6\%.
CAGE thus combines competitive detection performance with a
smaller neural model, lower peak inference memory, and shorter
inference time than the highest-scoring baseline.

\paragraph{\textbf{Performance on GCJ.}}
Table~\ref{tab:cross-dataset-comparison}(b) shows that CAGE achieves
the highest clone precision, clone F1, Macro-F1, and accuracy,
at 83.14\%, 83.29\%, 80.90\%, and 81.20\%, respectively.
Its Macro-F1 exceeds Toma, the strongest baseline on this
metric, by 14.20 percentage points.
Compared with UniXcoder, which provides the strongest baseline
clone F1 and accuracy, CAGE improves these metrics by 5.41 and
12.16 percentage points.
The Macro-F1 gain over CodeBERT reaches 27.48 percentage
points, showing that the advantage over the semantic-only
configuration also holds on GCJ.

The GCJ results reveal different precision--recall trade-offs.
UniXcoder and AST-T5 Base attain clone recall of 97.07\% and
93.04\%, respectively, but their precision remains approximately
65\%.
CAGE achieves 83.14\% precision at 83.44\% recall, producing
the highest clone F1.
Consistently, CAGE misclassifies 21.67\% of non-clone pairs as
clones, compared with 66.86\% for UniXcoder and 63.94\% for
AST-T5 Base.
Although CAGE misses more true clones than these two models,
the reduction in false positives exceeds the additional false
negatives on this test set.
Compared with Toma, CAGE reduces both types of error.
Its stronger overall performance therefore reflects substantially
fewer erroneous clone assignments and fewer classification errors
in total.

\begin{rqanswer}{RQ3}
\noindent
CAGE achieves competitive binary detection performance on OJClone and the highest Macro-F1 on GCJ among the evaluated models. Together with the fine-grained results, these findings support its applicability to both clone-type classification and binary clone detection.
\end{rqanswer}

\section{Discussion}
\label{sec:discussion}

CAGE's results demonstrate the importance of how complementary
evidence is organized. In isolation, compact AST statistics offer limited discriminative power, yet they enhance Type-4 classification performance when integrated with semantic and class-support evidence. Reversing
the fusion order reduces performance despite retaining the same
views. These findings indicate that a representation's contribution
should be assessed through the additional distinctions it enables
within the combined model, providing an empirical rationale for
CAGE's sequence of semantic--support fusion and structural
refinement.

The accompanying decline in Non-clone F1 on BCB identifies a
remaining challenge: improving functional clone recognition while
controlling false clone assignments. Addressing this boundary
requires more targeted evidence than aggregate scores alone
provide. Future work will examine difficult non-clone pairs and
expand the manually validated Type-4 subset to support more
detailed error analysis. Evaluation across additional languages
and projects will further test whether the fine-grained benefits
extend beyond the current Java benchmark.

Broader comparisons are also needed to establish the scope of
the architectural advantage. FCCA \cite{Hua2021FCCA} has public
source code, but its repository does not document a complete
experimental reproduction procedure. Its published results use
different label construction and partitioning protocols, so they
do not establish its performance relative to CAGE under our
setting. Reproducing FCCA with shared annotations and partitions
remains an important extension of the evaluation.

\section{Conclusion}
\label{sec:conclusion}

We presented CAGE for fine-grained code clone detection,
integrating explicit class support with pretrained semantic
representations before incorporating AST-derived structural
evidence. To support its evaluation, we constructed a manually
validated Type-4 subset from BCB's WT3/T4 candidates and
established a partitioning protocol that controls code identity
overlap.

Across ten runs, CAGE achieves a mean Macro-F1 of 88.64\% and
outperforms the baseline models in Table~\ref{tab:rq1-classwise}
in mean F1 for each of the four clone types. Its largest class-wise advantage is on Type-4, where
F1 exceeds the strongest baseline by 12.59 percentage points.
Matched ablations identify complementary contributions from
class support and structural evidence and favor the proposed
fusion order among the tested alternatives. Experiments with
separately trained models on OJClone and GCJ further demonstrate
CAGE's applicability to binary clone detection, extending its
effectiveness beyond fine-grained clone-type classification.

% Complete English appendices for insertion after the main text.
% Required preamble packages:
% \usepackage{amsmath,amssymb,booktabs,array,tabularx,listings}
% If the main document already contains \appendix at this position,
% retain only one instance of that command.
\appendix
\makeatletter
\@addtoreset{figure}{section}
\@addtoreset{table}{section}
\@addtoreset{equation}{section}
\@addtoreset{lstlisting}{section}
\makeatother
\renewcommand{\thefigure}{\thesection.\arabic{figure}}
\renewcommand{\thetable}{\thesection.\arabic{table}}
\renewcommand{\theequation}{\thesection.\arabic{equation}}
\renewcommand{\thelstlisting}{\thesection.\arabic{lstlisting}}
\captionsetup[figure]{name=Fig.}
\providecommand*{\theHfigure}{}
\renewcommand*{\theHfigure}{appendix.\thesection.\arabic{figure}}
\providecommand*{\theHtable}{}
\renewcommand*{\theHtable}{appendix.\thesection.\arabic{table}}
\providecommand*{\theHequation}{}
\renewcommand*{\theHequation}{appendix.\thesection.\arabic{equation}}
\providecommand*{\theHlstlisting}{}
\renewcommand*{\theHlstlisting}{appendix.\thesection.\arabic{lstlisting}}

\section{Type-4 Screening and Annotation Protocol}
\label{app:type4-annotation}

\subsection{Candidate Prescreening}

We first employ \texttt{gpt-6.1-sol} for Type-4 candidate prescreening, with the
temperature set to 0 and the maximum output limited to 180 tokens. Each request
contains two original Java code snippets, each truncated to the first 18,000
characters, without candidate labels or additional similarity features. As specified
in Listing~\ref{lst:type4-user-prompt}, the prescreening prompt emphasizes functional
equivalence by comparing observable program behaviors rather than relying solely on
lexical or structural similarity.

\subsection{Independent Expert Review and Dataset Integration}

Following prescreening, two domain experts independently review the retained candidates
to determine whether each code pair implements equivalent functionality. Their
assessment considers the consistency of inputs, outputs, state changes, side effects,
and exceptional behavior, while allowing differences in algorithms, data structures,
and control flow. For functionally equivalent candidates exhibiting Type-3-like
structural similarity, the experts further examine their syntactic and semantic
characteristics to resolve the clone category. Only pairs jointly confirmed as Type-4
clones are retained, while candidates with unresolved disagreements or ambiguous
classifications are excluded from the final positive subset. During dataset
integration, duplicate pairs and pairs with conflicting class labels are removed before
partitioning.

\subsection{Original Screening Prompt}

The original user prompt is reproduced in Listing~\ref{lst:type4-user-prompt}. The
placeholders \texttt{\{code\_a\}} and \texttt{\{code\_b\}} are replaced with the
corresponding Java snippets in each request.

\begin{lstlisting}[
    caption={User prompt for Type-4 prescreening.},
    label={lst:type4-user-prompt},
    language={},
    basicstyle=\ttfamily\footnotesize,
    breaklines=true,
    breakatwhitespace=false,
    columns=fullflexible,
    keepspaces=true,
    showstringspaces=false,
    numbers=none,
    frame=single
]
You are an expert in Java program analysis and code clone detection.

Determine whether the two Java code snippets below are a Type-4 (semantic) clone pair.

Use this definition:
- A Type-4 clone pair implements substantially the same functionality or behavior, even when the syntax, identifiers, control flow, APIs, and implementation strategy are significantly different.
- Do not call a pair Type-4 merely because both snippets are Java code, share a few tokens, perform a generic operation, or have a similar purpose at a very high level.
- Compare the concrete inputs, outputs, state changes, side effects, exceptional behavior, important constants, and the core algorithm or protocol.
- Type-1, Type-2, or Type-3 similarity alone is insufficient unless the pair is also semantically equivalent.
- If the snippets are incomplete or the evidence is insufficient, return false and use a lower confidence.

Return only one valid JSON object, with no Markdown and no additional text, using exactly this schema:
{"is_type4_clone": true or false, "confidence": number_between_0_and_1, "reason": "one concise English sentence"}

CODE SNIPPET A:
```java
{code_a}
```

CODE SNIPPET B:
```java
{code_b}
```
\end{lstlisting}

\section{CAGE Implementation and Reproducibility Details}
\label{app:implementation-details}

This appendix provides the implementation and reproducibility details of CAGE,
including the LightGBM class-support branch, the AST structural branch, the fusion
backbone, and the training configuration. Following the notation in the Methodology
section, let $x=(c_1,c_2)$ denote a code pair, $K$ the number of target classes, and
$d$ the representation dimension. The BCB implementation described below uses $K=5$
and $d=768$.

\subsection{LightGBM Class-Support Branch}
\label{app:lightgbm-branch}

The LightGBM branch converts explicit lexical and token-count evidence into a compact
class-support representation for fine-grained code clone classification. For each code
pair $x$, the branch computes 20 engineered features, denoted by
$\mathbf{x}_{\mathrm{exp}}(x)$, and applies a multiclass LightGBM predictor to obtain a
support vector $\mathbf{m}(x)\in[0,1]^K$. For BCB, $K=5$. The entries of
$\mathbf{m}(x)=[m_1(x),\ldots,m_K(x)]$ form the predictive distribution of the
LightGBM model and satisfy $\sum_{k=1}^{K}m_k(x)=1$.

The training-set support vectors are generated by five-fold out-of-fold prediction,
whereas the validation and test support vectors are generated by a LightGBM model
fitted on the complete training split. The TF-IDF transformation used by the lexical
features is fitted separately within each training fold to prevent held-out examples
from affecting feature construction. No class weights are applied to the LightGBM
objective.

The 20 explicit features are organized into four evidence families, as shown in
Table~\ref{tab:lightgbm-features}.

\begin{table*}[t]
\centering
\caption{Explicit features used by the LightGBM branch.}
\label{tab:lightgbm-features}
\small
\begin{tabularx}{\textwidth}{@{}>{\raggedright\arraybackslash}p{0.25\linewidth}c>{\raggedright\arraybackslash}X@{}}
\toprule
\textbf{Evidence family} & \textbf{Dim.} & \textbf{Features} \\
\midrule
Lexical similarity & 6 & Jaccard, Dice, Overlap, Cosine, Levenshtein, and TF-IDF cosine \\
Token counts and size relations & 9 & Unique-token counts of both fragments, common-token count, total-token counts of both fragments, whitespace-token counts of both fragments, token ratio, and absolute token-count difference \\
Similarity summary statistics & 4 & Mean, standard deviation, maximum, and minimum of the six similarity features \\
Cross-metric interactions & 1 & Cosine similarity multiplied by $1-\mathrm{Levenshtein}$ similarity \\
\midrule
\textbf{Total} & \textbf{20} &  \\
\bottomrule
\end{tabularx}
\end{table*}

The feature dimensions sum to 20, and no additional z-score or min-max normalization
is applied to the LightGBM inputs. The token ratio is computed as
\(\mathrm{ratio}(x)=\frac{\mathrm{tokens}_{c_1}}{\mathrm{tokens}_{c_2}+10^{-6}}\)
and is clipped to the interval $[0,10]$.
LightGBM maps the explicit feature vector $\mathbf{x}_{\mathrm{exp}}(x)$ to a raw
multiclass score vector
$\mathbf{z}^{\mathrm{LGBM}}(\mathbf{x}_{\mathrm{exp}}(x))\in\mathbb{R}^{K}$. The
class-support vector is computed by applying the multiclass probability mapping to this
score vector:

\begin{equation}
m_k(x)=
\frac{\exp\!\left(z_k^{\mathrm{LGBM}}\!\left(\mathbf{x}_{\mathrm{exp}}(x)\right)\right)}
{\displaystyle\sum_{j=1}^{K}\exp\!\left(z_j^{\mathrm{LGBM}}\!\left(\mathbf{x}_{\mathrm{exp}}(x)\right)\right)},
\qquad k=1,\ldots,K.
\end{equation}

In implementation, the output of LightGBM's \texttt{predict\_proba} function is used
directly as $\mathbf{m}(x)$ without additional normalization. The LightGBM
configuration is summarized in Table~\ref{tab:lightgbm-config}.

\begin{table*}[t]
\centering
\caption{LightGBM configuration.}
\label{tab:lightgbm-config}
\small
\begin{tabularx}{\textwidth}{@{}>{\raggedright\arraybackslash}X>{\raggedright\arraybackslash}p{0.38\linewidth}@{}}
\toprule
\textbf{Parameter} & \textbf{Value} \\
\midrule
Objective & Multiclass \\
Boosting rounds & 100 \\
Number of leaves & 166 \\
Learning rate & 0.0403565370 \\
Feature-sampling fraction & 0.6010569422 \\
$L_1$ regularization & 0.0005011127 \\
$L_2$ regularization & 0.7646112918 \\
\bottomrule
\end{tabularx}
\end{table*}

\subsection{AST-Derived Structural Tokens}
\label{app:ast-branch}

The structural branch extracts global AST statistics from both code fragments using
Tree-sitter for Java. Both named and anonymous AST nodes are included during traversal.
The 18 statistics cover four groups: global topology and scale, node composition and
diversity, control-flow and exception-handling constructs, and program-element
composition. The complete list of statistics is provided in
Table~\ref{tab:ast-statistics}.

\begin{table*}[t]
\centering
\caption{Structural statistics extracted from each code fragment.}
\label{tab:ast-statistics}
\small
\begin{tabularx}{\textwidth}{@{}>{\raggedright\arraybackslash}p{0.25\linewidth}c>{\raggedright\arraybackslash}X@{}}
\toprule
\textbf{Feature family} & \textbf{Dim.} & \textbf{Statistics} \\
\midrule
Global topology and scale & 4 & Maximum depth, log node count, mean number of children, and log maximum number of children \\
Node composition and diversity & 4 & Named-node ratio, leaf ratio, normalized node-type entropy, and node-type diversity \\
Control-flow and exception-handling constructs & 4 & Branch density, loop density, switch density, and exception density \\
Program-element composition & 6 & Call density, assignment/update density, declaration density, jump density, identifier density, and literal density \\
\midrule
\textbf{Total} & \textbf{18} &  \\
\bottomrule
\end{tabularx}
\end{table*}

For the $j$-th statistic, let $a_j(c_1)$ and $a_j(c_2)$ denote its values for the two
code fragments. Following the Methodology section, the normalized difference is
computed as

\begin{equation}
\delta_j(x)=\min\left(1,
\frac{|a_j(c_1)-a_j(c_2)|}{\max(|a_j(c_1)|,|a_j(c_2)|)+\epsilon}
\right),\qquad \epsilon=10^{-6}.
\end{equation}

The corresponding similarity is defined as $s_j(x)=1-\delta_j(x)$. For each statistic,
the pair representation is $\mathbf{v}_j(x)=[\delta_j(x),1-\delta_j(x)]$. The shared value encoder is defined as

\begin{equation}
g_{\mathrm{val}}(\mathbf{v}_j(x))=
W_{2}^{\mathrm{val}}\operatorname{GELU}\left(
W_{1}^{\mathrm{val}}\mathbf{v}_j(x)+\mathbf{b}_{1}^{\mathrm{val}}
\right)+\mathbf{b}_{2}^{\mathrm{val}}.
\end{equation}

It follows a $2\rightarrow64\rightarrow768$ architecture with GELU between the linear
layers and no activation after the final projection. Each encoded value is added to a
learned statistic-specific embedding $\mathbf{e}_j$ and normalized by per-token
LayerNorm, denoted by $\mathrm{LN}_{\mathrm{tok}}$. The 18 encoded structural values are
stacked as $\mathbf{Z}_{\mathrm{ast}}(x)\in\mathbb{R}^{18\times d}$, with $d=768$,
giving

\begin{equation}
\mathbf{Z}_{\mathrm{ast}}(x)=
\left[\mathrm{LN}_{\mathrm{tok}}\left(
g_{\mathrm{val}}\left([\delta_j(x),1-\delta_j(x)]\right)+\mathbf{e}_j
\right)\right]_{j=1}^{18}\in\mathbb{R}^{18\times d}.
\end{equation}

\subsection{CAGE Fusion Backbone}
\label{app:cage-fusion}

The semantic branch jointly encodes the two code fragments using the RoBERTa pair-input
format shown below, with a maximum input length of 512 tokens, including special
tokens.

\begin{quote}
\verb|<s> code_1 </s></s> code_2 </s>|
\end{quote}

With $\tau(\cdot)$ denoting subword tokenization, the input sequence follows the
notation in the Methodology section:
\(\mathbf{t}=(\langle s\rangle,\tau(c_1),\langle/s\rangle,
\langle/s\rangle,\tau(c_2),\langle/s\rangle)\).
The final-layer representation at the initial special token $\langle s\rangle$ is
denoted by $\mathbf{h}_{\mathrm{sem}}(x)=\mathrm{CodeBERT}(\mathbf{t})_{\langle
s\rangle}\in\mathbb{R}^{d}$, where $d=768$. The semantic representation and
class-support vector are concatenated as
\(\mathbf{r}_{\mathrm{cs}}(x)=[\mathbf{h}_{\mathrm{sem}}(x);\mathbf{m}(x)]\).

The fusion projection is defined as

\begin{equation}
\mathbf{h}_{\mathrm{cs}}(x)=W_{2}^{\mathrm{fusion}}
\operatorname{GELU}\left(\mathrm{LN}_{\mathrm{cs}}\left(
W_{1}^{\mathrm{fusion}}\mathbf{r}_{\mathrm{cs}}(x)+\mathbf{b}_{1}^{\mathrm{fusion}}
\right)\right)+\mathbf{b}_{2}^{\mathrm{fusion}}.
\end{equation}

The projection maps the 773-dimensional concatenated representation to the
768-dimensional semantic space.
The normalized class-support-enhanced semantic representation
$\mathbf{q}(x)=\mathrm{LN}_{q}(\mathbf{h}_{\mathrm{cs}}(x))$ serves as a single query
over the 18 structural-statistic tokens in an eight-head cross-attention layer. For one
sample, the query has shape $1\times d$, while the key and value matrices have shape
$18\times d$, with $d=768$. The cross-attention output is

\begin{equation}
\mathbf{u}_{\mathrm{ast}}(x)=\operatorname{MHA}\left(
\mathbf{q}(x),\mathbf{Z}_{\mathrm{ast}}(x),\mathbf{Z}_{\mathrm{ast}}(x)
\right)\in\mathbb{R}^{1\times d}.
\end{equation}

After removing the query-length axis, the output becomes a 768-dimensional vector. The
attention output is integrated with the class-support-enhanced semantic representation
through a residual connection and LayerNorm. The intermediate representation is
\(\mathbf{h}_{1}(x)=\mathrm{LN}_{1}(\mathbf{h}_{\mathrm{cs}}(x)+\mathbf{u}_{\mathrm{ast}}(x))\).
The final fused representation is computed as
\(\mathbf{h}_{\mathrm{fusion}}(x)=\mathrm{LN}_{2}(\mathbf{h}_{1}(x)+\operatorname{FFN}(\mathbf{h}_{1}(x)))\).

The feed-forward network follows a $768\rightarrow1536\rightarrow768$ architecture with
GELU activation. The residual path preserves the class-support-enhanced semantic
representation while incorporating the selected structural evidence.

\subsection{Training and Reproducibility Configuration}
\label{app:training-configuration}

The final fused representation is mapped to the class-probability distribution through
a linear classification head and softmax:
\(\hat{\mathbf{p}}(x)=\operatorname{softmax}(W_c\mathbf{h}_{\mathrm{fusion}}(x)+\mathbf{b}_c)\).

The neural components are optimized using unweighted cross-entropy with uniform label
smoothing. The smoothed target distribution is
\(\tilde{y}_{ik}=(1-\alpha)\mathbb{I}[y_i=k]+\frac{\alpha}{K}\),
with \(\alpha=0.1\). As in the Methodology section, $y_i$ denotes the ground-truth class
of sample $x_i$, $k$ indexes a target class, and $\mathbb{I}[\cdot]$ is the indicator
function. For the BCB label space, the ground-truth class receives target value $0.92$,
while every other class receives $0.02$. Label smoothing is applied uniformly to all
classes and is not intended to compensate for class imbalance.

Each active neural module is jointly optimized with AdamW for five epochs using a batch
size of 32. CodeBERT and the AST value encoder use a learning rate of
$2\times10^{-5}$, while the remaining active AST-attention, fusion, and classification
parameters use $1\times10^{-4}$. Training uses an 80-step linear warmup followed by
linear learning-rate decay. The checkpoint with the highest validation Macro-F1 is
selected for final evaluation.

The main experiments use ten random seeds ranging from 2029 to 2038. For each seed,
CodeBERT is initialized from the same pretrained checkpoint, whereas the fusion modules
and classification head are newly initialized. The neural run and its corresponding
LightGBM model use the same random seed. All ablation variants share the same data
splits, input representations, optimization schedule, and checkpoint-selection
criterion. The reported results are computed as the mean and sample standard deviation
over all ten seeds. Experiments are conducted using three NVIDIA GeForce RTX 3090 GPUs.
The hardware configuration is kept fixed across all reported experiments.

\bibliographystyle{elsarticle-num}

\bibliography{cas-refs}
\end{document}